\documentclass{SciPost}

\hypersetup{
    colorlinks,
    linkcolor={red!50!black},
    citecolor={blue!50!black},
    urlcolor={blue!80!black}
}

\usepackage[bitstream-charter]{mathdesign}
\usepackage{booktabs}
\usepackage{float}
\usepackage{array}

\usepackage[export]{adjustbox}
\usepackage{subcaption}

\usepackage{amsmath}
\usepackage{bm}

\DeclareSymbolFont{usualmathcal}{OMS}{cmsy}{m}{n}
\DeclareSymbolFontAlphabet{\mathcal}{usualmathcal}

\fancypagestyle{SPstyle}{
\fancyhf{}
\lhead{\colorbox{scipostblue}{\bf \color{white} ~SciPost Physics Community Reports }}
\rhead{{\bf \color{scipostdeepblue} ~Submission }}

\fancyfoot[C]{\textbf{\thepage}}
}

\newcommand{\mhh}{m_{hh}}

\newcommand{\muf}{\mu_\mathrm{F}}
\newcommand{\mur}{\mu_\mathrm{R}}

\usepackage{comment}

\usepackage[dvipsnames]{xcolor}

\begin{document}

\pagestyle{SPstyle}
%
%
%
\begin{center}{\Large \textbf{\color{scipostdeepblue}{
        Higgs boson pair production in HEFT and SMEFT: NLO QCD cross sections as functions of Wilson coefficients
}}}\end{center}

\begin{center}\textbf{
Manosch B\"ar\textsuperscript{1,2},
Bakar Chargeishvili\textsuperscript{1},
Gudrun Heinrich\textsuperscript{1}
}\end{center}

\begin{center}
{\bf 1} Institute for Theoretical Physics, Karlsruhe Institute
  of Technology (KIT), 76131 Karlsruhe, Germany
\\
{\bf 2}  Radboud University, 6500 GL Nijmegen, The Netherlands
%
\\[\baselineskip]
\href{mailto:manosch.baer@kit.edu}{\small manosch.baer@partner.kit.edu},
\href{mailto:bakar.chargeishvili@kit.edu}{\small bakar.chargeishvili@kit.edu},  
\href{mailto:gudrun.heinrich@kit.edu}{\small gudrun.heinrich@kit.edu}, 
\end{center}

\section*{\color{scipostdeepblue}{Abstract}}
\textbf{\boldmath{%
We present a new and efficient way to produce flexible  parametrisations of total and differential cross sections for Higgs boson pair production as a function of Wilson coefficients in HEFT and SMEFT with both linear and quadratic truncation, and we provide updated coefficients with reliable uncertainty estimates.
%
}}

\vspace{\baselineskip}

\noindent\textcolor{white!90!black}{%
\fbox{\parbox{0.975\linewidth}{%
\textcolor{white!40!black}{\begin{tabular}{lr}%
  \begin{minipage}{0.6\textwidth}%
    {\small Copyright attribution to authors. \newline
    This work is a submission to SciPost Phys. Comm. Rep. \newline
    License information to appear upon publication. \newline
    Publication information to appear upon publication.}
  \end{minipage} & \begin{minipage}{0.4\textwidth}
    {\small Received Date \newline Accepted Date \newline Published Date}%
  \end{minipage}
\end{tabular}}
}}
}\newpage


\vspace{10pt}
\noindent\rule{\textwidth}{1pt}
\tableofcontents
\noindent\rule{\textwidth}{1pt}
\vspace{10pt}


\section{Introduction}

The discovery of the Higgs boson in 2012 by the ATLAS and CMS collaborations at the Large Hadron Collider (LHC) at CERN~\cite{ATLAS:2012yve,CMS:2012qbp} marked an important milestone, confirming the mechanism of electroweak symmetry breaking. 
However, the form of the Higgs potential postulated in the Standard Model (SM), being determined by the Higgs boson mass and the Higgs-boson self-couplings, has not yet been confirmed. While the Higgs boson mass has been measured at permil level meanwhile, a precise determination of the Higgs boson self couplings is difficult due to the small cross sections of multi-Higgs production.
The  trilinear self-coupling $\lambda_3$ enters Higgs boson pair production at leading order (LO), while 
the quartic coupling $\lambda_4$ is only accessible through triple Higgs production, or indirectly through
the NLO electroweak corrections to di-Higgs production.
Constraining $\lambda_3$ will be one of the main goals of the High-Luminosity LHC programme, as deviations from the SM prediction for $\lambda_3$ could serve as a smoking gun for physics beyond the Standard Model. 

Measuring Higgs boson pair production is challenging because the cross section for di-Higgs production in gluon fusion is about a factor of thousand smaller than the one for single Higgs production. Nevertheless, continuous experimental efforts led to improved constraints on the trilinear coupling modifier $\kappa_\lambda$, and a recent combination of ATLAS and CMS data led to the 95\%\,CL interval $-0.71 < \kappa_\lambda < 6.1$ \cite{CMS:2026nuu}. 

Imprints of physics beyond the SM residing at scales much higher than the electroweak (EW) scale can be parametrised by 
Effective Field Theories (EFTs).
Two main classes of EFTs can be considered, 
the Standard Model Effective Field Theory (SMEFT)~\cite{Buchmuller:1985jz,Grzadkowski:2010es,Brivio:2017vri,Isidori:2023pyp,Aebischer:2025qhh}, where the Higgs field transforms as a complex doublet under $SU(2)_L$, 
and the Higgs Effective Field Theory (HEFT)~\cite{Feruglio:1992wf,Burgess:1999ha,Grinstein:2007iv,Contino:2010mh,Alonso:2012px,Buchalla:2013rka,Buchalla:2013eza,Brivio:2025yrr}, where the Higgs boson is an electroweak singlet.
Therefore, SMEFT is by construction an expansion around the SM, where the expansion parameter is $1/\Lambda$ with  $\Lambda$ being the New Physics scale. 
The cross sections in both HEFT and SMEFT can be represented as polynomials in the Wilson coefficients that contribute at a given order in perturbation theory (QCD, EW) and in the EFT expansion. Once the coefficients of the different combinations of Wilson coefficients are determined, this parametrisation is very useful because it allows a variation of the Wilson coefficients without the need to re-run the corresponding Monte-Carlo program. For HEFT, this has first been done at LO 
in Refs.~\cite{Azatov:2015oxa,Carvalho:2015ttv} and later, based on NLO QCD corrections~\cite{Borowka:2016ehy}, in Refs.~\cite{Buchalla:2018yce,Capozi:2019xsi}. 
In Ref.~\cite{deFlorian:2021azd}, such a parametrisation has been given at approximate NNLO QCD level within HEFT.
At differential level, mostly the invariant mass of the di-Higgs system $\mhh$ has been considered, because it is very sensitive to shape changes as a function of the Wilson coefficients.
This allowed for a detailed analysis of $\mhh$ shapes based on a cluster analysis that scans the EFT parameter space for similar shapes. 

In Refs.~\cite{Carvalho:2017vnu,Alasfar:2023xpc,Cadamuro:2025car}, a further step has been made, using such parametrisations available for one observable as reweighting factors to obtain a different observable. In Ref.~\cite{Cadamuro:2025car}, in addition a convex combination of several reference samples is used. The aim is to retrieve something that comes close to an ``event weight" that incorporates the EFT effects relative to the (usually SM) reference sample.
Such an ``event level reweighting" method has been further developed in Ref.~\cite{Androsov:2971417}, parametrising
the cross section in a triple differential (3D) way.  The latter method is more flexible for experimental analyses, while the 1D method, being tailored to a particular observable, retains the maximum of information for this observable and allows detailed theoretical studies of the effects of the different operators in a fast way.

The parametrisations for the $\mhh$ distributions at NLO QCD derived in Ref.~\cite{Buchalla:2018yce} have some deficiencies: they are based on relatively few samples entering the fit, no correlated uncertainties and no $\chi^2$ values were given.
In the present work, we present improved values for 
the coefficients of the polynomial in the anomalous couplings entering the cross section, the so-called ``$A_i$ coefficients'', defined in eq.\,(\ref{eq:HEFT_Ai_NLO}).
They have been obtained with a novel method and based on a much larger data set. 
In addition, we present $A_i$ coefficients for SMEFT based on the \texttt{Powheg-V2} code \texttt{ggHH\_SMEFT}~\cite{Heinrich:2022idm}, including sub-leading operators~\cite{Heinrich:2023rsd}, for both the linear and the quadratic truncation option in the $1/\Lambda$ expansion.
After a description of the theoretical framework in Section~\ref{sec:theory}, we explain the new procedure to obtain the $A_i$ coefficients in Section~\ref{sec:method}.
We illustrate the effects of the different operators and the truncation in SMEFT in Section~\ref{sec:results}, before we conclude. The appendix contains additional information about the fits and complementary figures.

\section{NLO QCD cross sections as polynomials in Wilson coefficients}
\label{sec:theory}

\subsection{HEFT}

The relevant terms of the HEFT Lagrangian for Higgs boson pair production via gluon fusion are given by~\cite{Buchalla:2018yce}
\begin{equation}
\label{eq:L_HEFT}
    \mathcal{L} \supset -m_t \left( c_t \frac{h}{v} + c_{tt} \frac{h^2}{v^2} \right) \bar{t} t - c_{hhh} \frac{m_h^2}{2v} h^3 + \frac{\alpha_s}{8\pi} \left( c_{ggh} \frac{h}{v} + c_{gghh} \frac{h^2}{v^2} \right) G_{\mu\nu}^a G^{a,\mu\nu}.
\end{equation}
Here $v$
is the vacuum expectation value of the Higgs field, $m_t$ and $m_h$ denote the top-quark and Higgs boson masses, and $G^a_{\mu\nu}$ is the gluon field strength tensor.
The first two terms describe the Higgs boson interactions with top quarks, the third term denotes the Higgs boson self-interactions, and the last two terms encode the anomalous Higgs-gluon interactions, which must come from contracted loops in a renormalisable UV completion. In the SM, $c_{hhh} = c_{t} = 1$ and $c_{tt}=c_{ggh}=c_{gghh}=0$. The chromomagnetic operator is not included in (\ref{eq:L_HEFT}) because it is also a loop-generated operator, which would be inserted into a SM one-loop diagram and therefore it is considered as subleading compared to the $c_{ggh}$ and $c_{gghh}$ terms, which lead to tree-level interactions. For the inclusion of subleading contributions we refer to \cite{Brivio:2025sib}.

  
The cross section for $pp \to hh$ via gluon fusion can be expressed as a polynomial in the Wilson coefficients $c_i$:
\begin{equation}
\begin{split}
    \sigma_{NLO} & = A_1 \, c_t^4 + A_2 \, c_{tt}^2 + A_3 \, c_t^2 \, c_{hhh}^2 + A_4 \, c_{ggh}^2 \, c_{hhh}^2 \, + A_5 \, c_{gghh}^2 + A_6\,  c_{tt}\, c_t^2 + A_7\, c_t^3\,  c_{hhh} \\ 
    & + A_8\, c_{tt}\, c_t \, c_{hhh} + A_9\, c_{tt}\, c_{ggh}\, c_{hhh} + A_{10}\, c_{tt}\, c_{gghh} + A_{11}\, c_t^2\, c_{ggh}\, c_{hhh} + A_{12}\, c_t^2\, c_{gghh} \\
    & + A_{13}\, c_{t}\, c_{hhh}^2\, c_{ggh} + A_{14}\, c_{t}\, c_{hhh}\, c_{gghh} + A_{15}\, c_{ggh}\, c_{hhh}\, c_{gghh} + A_{16}\, c_t^3\, c_{ggh} \\
    & + A_{17}\, c_{t}\, c_{tt}\, c_{ggh} + A_{18}\, c_{t}\,c_{ggh}^2\, c_{hhh} + A_{19}\, c_{t}\, c_{ggh}\, c_{gghh} + A_{20}\, c_t^2\, c_{ggh}^2 \\
    & + A_{21}\, c_{tt}\, c_{ggh}^2 + A_{22}\, c_{ggh}^3\, c_{hhh} + A_{23}\, c_{ggh}^2\, c_{gghh}\;.
\end{split}
\label{eq:HEFT_Ai_NLO}
\end{equation}

The first 15 terms already arise at Born level, while the remaining 8 terms only arise at NLO QCD, while at NNLO QCD 25 different coupling combinations can occur~\cite{deFlorian:2021azd}. 
As HEFT is not an expansion around the SM, no linearisation (or truncation at quadratic order) in the anomalous couplings $c_i$ is required.
The $A_i$ coefficients depend on the renormalisation and factorisation scales $\mur,\muf$, and of course on the centre-of-mass energy and the other parameters used to calculate $\sigma$, such as the top quark mass, where we used the on-shell renormalisation scheme with $m_t=173$\,GeV.
The Wilson coefficients $c_i$ are not subject to renormalisation group (RGE) running at this order because the QCD renormalisation factorises.


\subsection{SMEFT}

For the SMEFT Lagrangian in the Warsaw basis~\cite{Grzadkowski:2010es}  we take into account all the leading dimension-6 operators, as well as some subleading operators that may have phenomenological relevance. We start from the following Lagrangian:
\begin{equation}
\begin{aligned}
 \mathcal{L}_{\rm SMEFT}^{(6)} \supset
&\frac{C_{H\Box}}{\Lambda^2} (\phi^{\dagger} \phi)\Box (\phi^{\dagger } \phi)
+ \frac{C_{H D}}{\Lambda^2}(\phi^{\dagger} D_{\mu}\phi)^*(\phi^{\dagger}D^{\mu}\phi)
+ \frac{C_H}{\Lambda^2} (\phi^{\dagger}\phi)^3 
\\ &
+\frac{C_{uH}}{\Lambda^2} \left( \phi^{\dagger}{\phi}\bar{Q}_L\tilde{\phi} t_R + {\rm h.c.}\right)
+\frac{C_{H G}}{\Lambda^2} \phi^{\dagger} \phi G_{\mu\nu}^a G^{\mu\nu,a}
\\ &
+\frac{C_{tG}}{\Lambda^2} 
\left(\bar Q_L\sigma^{\mu\nu}T^aG_{\mu\nu}^a\tilde\phi t_R +{\rm h.c.}\right)
\\ &
+\frac{C_{Qt}^{(1)}}{\Lambda^2}\bar{Q}_L\gamma^\mu Q_L\bar{t}_R\gamma_\mu t_R
+\frac{C_{Qt}^{(8)}}{\Lambda^2}\bar{Q}_L\gamma^\mu T^aQ_L\bar{t}_R\gamma_\mu T^a t_R
\\ &
+\frac{C_{QQ}^{(1)}}{\Lambda^2}\bar{Q}_L\gamma^\mu Q_L\bar{Q}_L\gamma_\mu Q_L
+\frac{C_{QQ}^{(8)}}{\Lambda^2}\bar{Q}_L\gamma^\mu T^aQ_L\bar{Q}_L\gamma_\mu T^a Q_L
+\frac{C_{tt}}{\Lambda^2}\bar{t}_R\gamma^\mu t_R\bar{t}_R\gamma_\mu t_R\;,
\end{aligned}
\label{eq:SMEFT_incl_subleading}
\end{equation}
where, $C_{uH}$ modifies the top Yukawa coupling, i.e.\ we retain only its third-generation component.

It has been shown in Ref.~\cite{Heinrich:2023rsd} that the numerical impact of the operators in the last line of eq.~(\ref{eq:SMEFT_incl_subleading}) is very small; therefore we will neglect them in the following.
The operators in the 3rd and 4th line, $C_{tG}, C_{Qt}^{(1)}$ and $C_{Qt}^{(8)}$, are subleading compared to the operators in the first and second line, because the 4-top operators enter at two loops and the chromomagnetic operator is loop-suppressed when stemming from a weakly coupled, renormalisable UV completion~\cite{Buchalla:2022vjp,Arzt:1994gp}.

Expanding the Higgs doublet $\phi$ around its vacuum
expectation value and applying a field redefinition to the physical Higgs boson $h$
\begin{align}
h\to h+v^2\frac{C_{H,\textrm{kin}}}{\Lambda^2}\left(h+\frac{h^2}{v}+\frac{h^3}{3v^2}\right)\;,\label{eq:field_redefinition}
\end{align}
with
\begin{equation}
    C_{H,\textrm{kin}}:=C_{H\Box}-\frac{1}{4}\,C_{HD}\;,
\label{eq:CHkin}
\end{equation}
the Higgs kinetic term acquires its canonical form and derivative Higgs self-interactions are removed (up to ${\cal O}\left(\Lambda^{-4}\right)$ terms).

Squaring the amplitude to form the cross section, we consider two types of truncation.
The linear truncation is given by
\begin{align}
|\mathcal{A}|^2_{\text{linear}}
=
|\mathcal{A}_{\text{SM}}|^2
+
\frac{2}{\Lambda^2}
\sum_i C_i
\,\mathrm{Re}
\left(
\mathcal{A}_{\text{SM}} \mathcal{A}_i^*
\right)\;.
\label{eq:linear}
\end{align}
The quadratic truncation is given by
\begin{align}
|\mathcal{A}|^2_{\text{quadratic}}
=
|\mathcal{A}_{\text{SM}}|^2
+
\frac{2}{\Lambda^2}
\sum_i C_i
\,\mathrm{Re}
\left(
\mathcal{A}_{\text{SM}} \mathcal{A}_i^*
\right)
+
\frac{1}{\Lambda^4}
\sum_{i,j}
C_i C_j
\, \mathcal{A}_i \mathcal{A}_j^* \;.
\label{eq:quadratic}
\end{align}
In contrast to the HEFT case, the Wilson coefficients $C_i$ are subject to RGE effects at NLO QCD, and the 
running can be calculated with the \texttt{ggHH\_SMEFT} program~\cite{Heinrich:2024rtg}. However, it has been switched off for the $A_i$ coefficients presented here, because the running induces mixing between the Wilson coefficients and therefore it would invalidate the representation where polynomial coefficients can be uniquely assigned to a certain combination $C_i C_j$. Furthermore, they would then depend on a scale $\mu_{\mathrm{EFT}}$ in addition to $\mur, \muf$.
We have explored the impact of RGE effects in the setting where $\mu_{\mathrm{EFT}}=\mhh/2$. It was found that omitting the running leads to noticeably larger scale-variation uncertainties on $A_i$ coefficients, suggesting that logarithmic contributions from the RGE running play a non-negligible role in the cancellation of logarithms involving $\mur$ and $\muf$. A more detailed investigation of the interplay between RGE running and renormalisation/factorisation scale dependence in this context warrants future study.


\section{Procedure to determine the $A_i$ coefficients}
\label{sec:method}

Our objective is to build a fast and accurate surrogate for  di-Higgs production in an EFT parametrisation, both at total cross section level and for differential distributions.
As described in the previous Section, at a given perturbative order, the cross section in an EFT parametrisation can be expressed as a polynomial in the Wilson coefficients $c_i$, with kinematic-dependent $A_i$-coefficients encoding the full NLO QCD dynamics. 
Once these $A_i$ are determined from a finite set of Monte Carlo runs, the cross section at any EFT point can be obtained analytically, eliminating the need to re-run the generator. 
A disadvantage of this method is the fact that, for differential distributions, the $A_i$-coefficients need to be determined for each observable; in addition, they depend on a particular binning. In this sense, the method is complementary to the 
reweighting method advocated in Refs.~\cite{Cadamuro:2025car,Androsov:2971417}, which is closer to a surrogate at event level, but less targeted to a specific observable. The authors of Ref.~\cite{Androsov:2971417}, have compared their 3D results collapsed to 1D to our 1D results. The results agree within their uncertainties in the ranges where they are expected to agree. As our fits are based on smaller intervals of the anomalous couplings, oriented at current experimental constraints, it is expected that they do not model very well $\mhh$ spectra based on extreme values of the anomalous couplings, such as e.g. $c_{hhh}=-18$.

This study extends previous work~\cite{Buchalla:2018yce, deFlorian:2021azd, Alasfar:2023xpc} in several key aspects. 
First, we explore a broader range of kinematics by presenting differential cross section results in the di-Higgs invariant mass $\mhh$, and the transverse momenta of the leading and subleading Higgs bosons, $p_{T,h_1}$ and $p_{T,h_2}$. 
Second, we employ a Latin Hypercube Sampling (LHS) strategy~\cite{LatinHyperCube} to efficiently cover the multi-dimensional parameter space, ensuring better sampling uniformity compared to random or grid-based approaches. Third, and most importantly, we implement a rigorous cross-validation procedure using independent datasets, providing a global assessment of the parametrisation quality across the entire parameter space.

The binning is chosen to balance statistical precision with kinematic resolution. 
For $\mhh$, we use $20$~GeV bins in the range $250 \leq \mhh < 850$~GeV, $50$~GeV bins for $850 \leq \mhh < 1500$~GeV, and a single final bin for the remainder of the spectrum. 
The $p_{T,h_i}$ distributions are binned uniformly in $10$~GeV intervals up to $1000$~GeV.

NLO samples are generated with the \texttt{ggHH}~\cite{Heinrich:2020ckp} and \texttt{ggHH\_SMEFT}~\cite{Heinrich:2022idm,Heinrich:2023rsd} packages in the \texttt{POWHEG-BOX-V2}~\cite{Alioli:2010xd} at $\sqrt{s}=13.6$~TeV using the \texttt{PDF4LHC21\_40} PDF set. 
The central input parameters are summarised in \autoref{tab:fit_settings}.

\begin{table}[h]
\centering
\caption{Inputs for the \texttt{POWHEG-BOX-V2} codes \texttt{ggHH} and \texttt{ggHH\_SMEFT}.}
\begin{tabular}{c|c}
\hline
\textbf{Input} & \textbf{Value} \\ \hline
$m_t$ & $173.0 \, \mathrm{GeV}$ \\
$m_h$ & $125.0 \, \mathrm{GeV}$ \\
PDF & \texttt{PDF4LHC21\_40} \\
$\alpha_s(m_Z)$ & 0.118 \\
$\sqrt{s}$ & $13.6 \, \mathrm{TeV}$ \\
$\Lambda$ & $1 \, \mathrm{TeV}$ \\
\hline
\end{tabular}
\label{tab:fit_settings}
\end{table}

The $A_i$-coefficients are extracted via an iterative least-squares procedure. 
Each iteration begins by generating a new training population with a Latin Hypercube Sampler. 
The LHS divides each Wilson-coefficient axis into $n$ evenly spaced intervals, where $n$ is the number of samples, and places exactly one random sample in each interval. 
By construction, the projection onto any single parameter is uniformly distributed, while the multi-dimensional spread is maximised. 
This avoids the clustering and gaps typical of naive random sampling, ensuring that the fit is trained on a globally representative view of the EFT space.
The sampling ranges are fixed by the validity domains of the two EFT parametrisations, discussed in Section~\ref{sec:results}: in HEFT they are set by current experimental constraints on the Higgs couplings~\cite{CMS:2025ngq,ATLAS:2024ish}, and in SMEFT by the exclusion bounds of Refs.~\cite{terHoeve:2025gey,DiNoi:2025uhu}, tightened to guarantee positive differential cross sections in all bins (cf.~\autoref{tab:SMEFT_bounds_adjusted}). We note that the $A_i$ coefficients themselves are not restricted to any interval; they are determined freely by the fit.

The full sample is then split into independent training and validation sets using multi-label stratification~\cite{MLStrat}. 
The split is performed simultaneously on the inputs (Wilson coefficients) and outputs (cross sections) to guarantee that both the EFT parameter space and the kinematic distributions are evenly represented in each subset. 
To prevent any stratification bin from becoming underpopulated, we use a conservative number of quantiles -- specifically, one quarter of the maximum allowed by the total sample size and the chosen validation fraction. 
We adopt a 5-fold split ($20\%$ validation) for the HEFT and SMEFT quadratic truncations, and a 4-fold split for the SMEFT linear truncation. For the latter, only eight $A_i$-coefficients are constrained, such that a larger validation fraction is affordable.

For each bin $b$ of each distribution, the parametrisation takes the form 
\[
\sigma^{\mathrm{fit}}_b(\vec c) = \sum_k A_{k,b}\, P_k(\vec c),
\]
where $P_k(\vec c)$ are the monomials in the Wilson coefficients and the ``data'' are the \texttt{POWHEG} predictions $\sigma^{\mathrm{POWHEG}}_b(\vec c^{(j)})$, with statistical uncertainties $\delta\sigma^{\mathrm{POWHEG}}_b$, at the sampled parameter points $\vec c^{(j)}$. Since the model is linear in the $A_{k,b}$, they are obtained from a weighted linear least-squares fit over all parameter points and bins simultaneously, minimising
\begin{equation}
\chi^2 = \sum_{j,\,b} \frac{\big[\sigma^{\mathrm{POWHEG}}_b(\vec c^{(j)}) - \sigma^{\mathrm{fit}}_b(\vec c^{(j)})\big]^2}{\big(\delta\sigma^{\mathrm{POWHEG}}_b\big)^2} \,,
\end{equation}
and the statistical uncertainties on the $A_{k,b}$ are extracted from the diagonal of the covariance matrix. The quality of the parametrisation is judged by the reduced-$\chi^2$, computed on the training points and, more importantly, on the independent validation set, which never entered the fit and therefore provides a genuine goodness-of-fit test. The entire procedure -- sampling, splitting, fitting, and scoring -- is repeated iteratively with fresh LHS points until the reduced-$\chi^2$ values for both sets converge to a stable, satisfactory agreement.
The final fits were performed using a number n$_{\mathrm{points}}$ of parameter points in the space of Wilson coefficients and a number n$_{\mathrm{folds}}$ of splittings as listed in \autoref{tab:points}. For the linear truncation in SMEFT less folds are used compared to the other frameworks to ensure that the parameter space is properly covered across all folds.

\begin{table}[h]
\centering
\caption{Final statistics for fitting.}
\begin{tabular}{c|c|c}
\hline
\textbf{Framework} & $\mathbf{n_{points}}$ & $\mathbf{n_{folds}}$ \\ \hline
HEFT & 1400 & 5 \\
SMEFT linear & 350 & 4 \\
SMEFT quadratic & 2100 & 5 \\
\hline
\end{tabular}
\label{tab:points}
\end{table}

We note that there is an intrinsic uncertainty stemming from the fact that the grid that is encoding the two-loop virtual contributions to the NLO QCD corrections, calculated in Ref.~\cite{Borowka:2016ehy}, has deficiencies. It has been constructed based on SM-type event distributions and therefore is not very dense in the low-$\mhh$ region and in the high-energy region. Work to improve this situation is in progress.

\begin{figure}[h]
    \centering
    \includegraphics[width=0.9\linewidth]{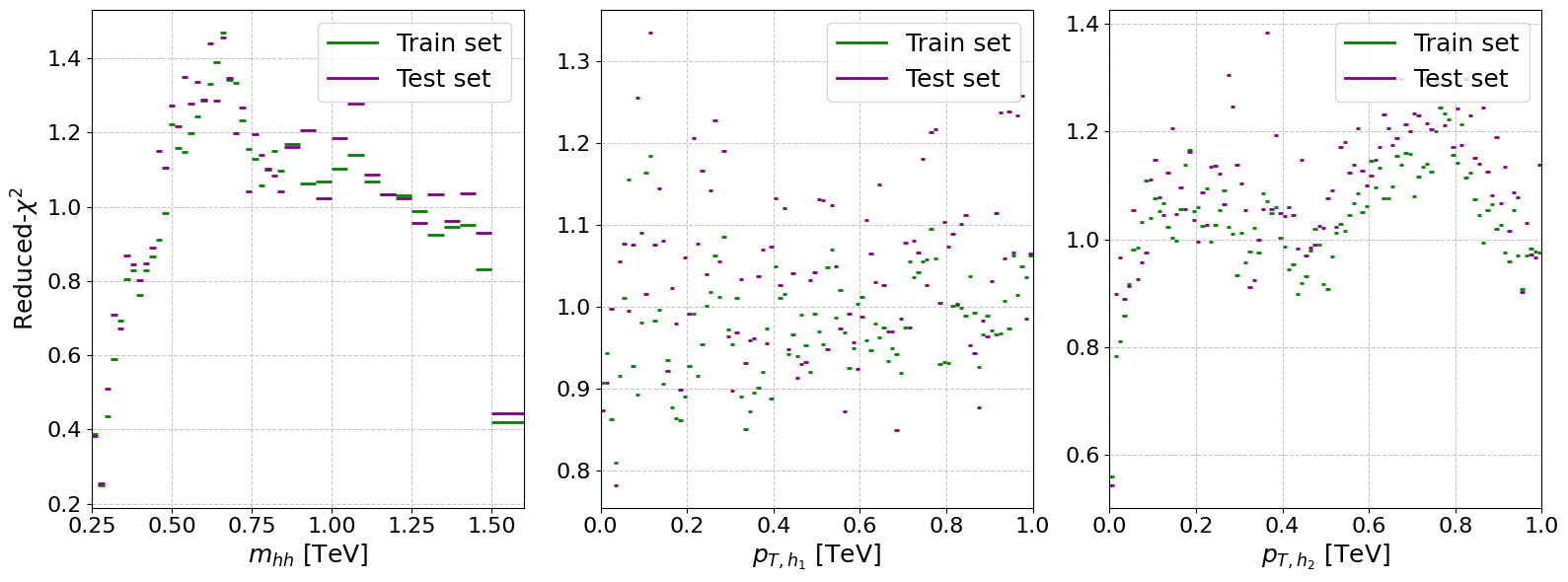}
    \caption{Reduced $\chi^2$ per bin for the HEFT fit of eq.\,(\ref{eq:HEFT_Ai_NLO}) in the $\mhh$, $p_{T,h_1}$, and $p_{T,h_2}$ distributions. Each value is displayed as a horizontal bar spanning the full width of its bin, such that the non-uniform binning is directly visible. Bin sizes in $\mhh$ are set to $20$~GeV bins in the range $250 \leq \mhh < 850$~GeV, $50$~GeV bins for $850 \leq \mhh < 1500$~GeV, and a single final overflow bin for the remainder of the spectrum; for $p_{T,h_i}$ we use $10$~GeV bins everywhere.}
    \label{fig:chi_squared_HEFT}
\end{figure}

The final reduced-$\chi^2$ distributions for the HEFT fit are shown in \autoref{fig:chi_squared_HEFT}; corresponding results for the SMEFT linear and quadratic truncations are collected in \autoref{fig:SMEFTl_chi2} and \autoref{fig:SMEFTq_chi2} of \autoref{Appendix:reduced_chi_2}.

The sets of $A_i$-coefficients are provided as ancillary files to the arXiv submission. 
\section{Results}
\label{sec:results}

We present NLO QCD differential cross sections for Higgs boson pair production in the di-Higgs invariant mass \(m_{hh}\) and the transverse momenta of the leading and subleading Higgs bosons, \(p_{T,h_1}\) and \(p_{T,h_2}\). Scale uncertainties are obtained from a three-point variation of the central scale \(\mu_R = \mu_F = c \cdot m_{hh}/2\) with \(c \in \{1/2, 1, 2\}\). Results are shown for both HEFT and SMEFT using the surrogate models trained on POWHEG samples at \(\sqrt{s}=13.6\) TeV. Statistical uncertainties of the fit are substantially smaller than those of the underlying Monte Carlo, as the parametrisation smooths bin-to-bin fluctuations while preserving the physics encoded in the Wilson coefficients.

\subsection{HEFT}
\label{sec:results_heft}

Benchmark points representing qualitatively distinct kinematic regimes are defined in Table~\ref{tab:benchmark_points}. BM1 (\(c_{hhh}=5.105\)) enhances the low-\(m_{hh}\) region by modifying the triangle-box interference near threshold. BM3 produces a pronounced high-mass tail through non-zero gluon operators \(c_{ggh}\) and \(c_{gghh}\). BM6 (\(c_{hhh}=-0.684\)) generates a characteristic double-peak structure in \(m_{hh}\) due to a sign flip in the triangle amplitude. The SM point serves as reference.

\begin{table}[htb]
\centering
\caption{Benchmark points in HEFT (from Ref.~\cite{Heinrich:2022idm}) with NLO QCD cross sections. The latter have been produced with the code \texttt{ggHH}~\cite{Heinrich:2020ckp}.}
\begin{tabular}{l|ccccc|c}
\hline
 & \(c_{hhh}\) & \(c_t\) & \(c_{tt}\) & \(c_{ggh}\) & \(c_{gghh}\) & \(\sigma\) [fb] \\
\hline
BM1 & 5.105 & 1.1 & 0 & 0 & 0 & \(98.27 \pm 0.11\) \\
BM3 & 2.21 & 1.05 & \(-\frac13\) & 0.5 & 0.25 & \(77.42 \pm 0.11\) \\
BM6 & $-0.684$ & 0.9 & \(-\frac16\) & 0.5 & 0.25 & \(95.90 \pm 0.12\) \\
SM  & 1 & 1 & 0 & 0 & 0 & \(30.32 \pm 0.05\) \\
\hline
\end{tabular}
\label{tab:benchmark_points}
\end{table}

\begin{figure}[htb]
    \centering
    \includegraphics[width=0.3\textwidth]{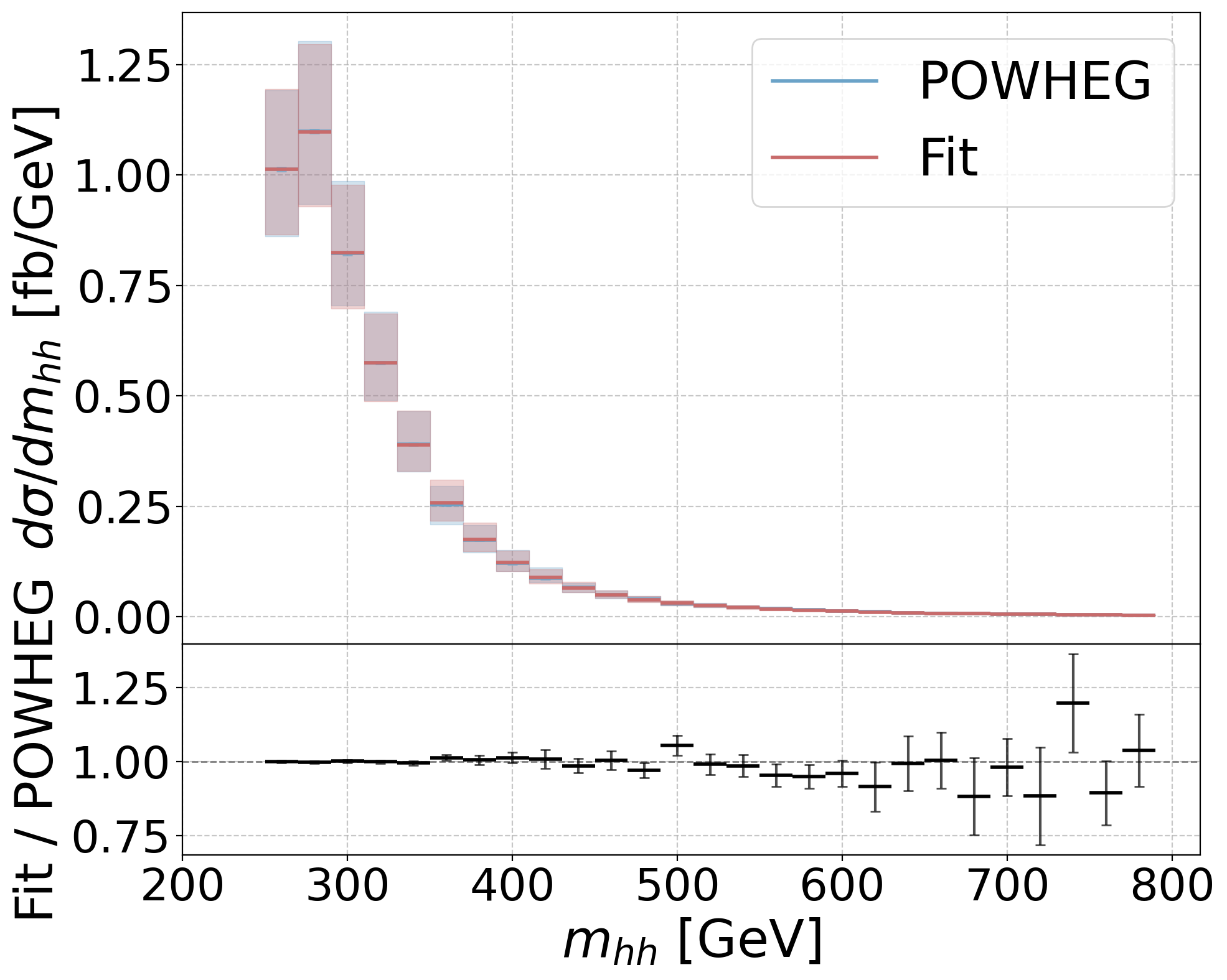}
    \includegraphics[width=0.3\textwidth]{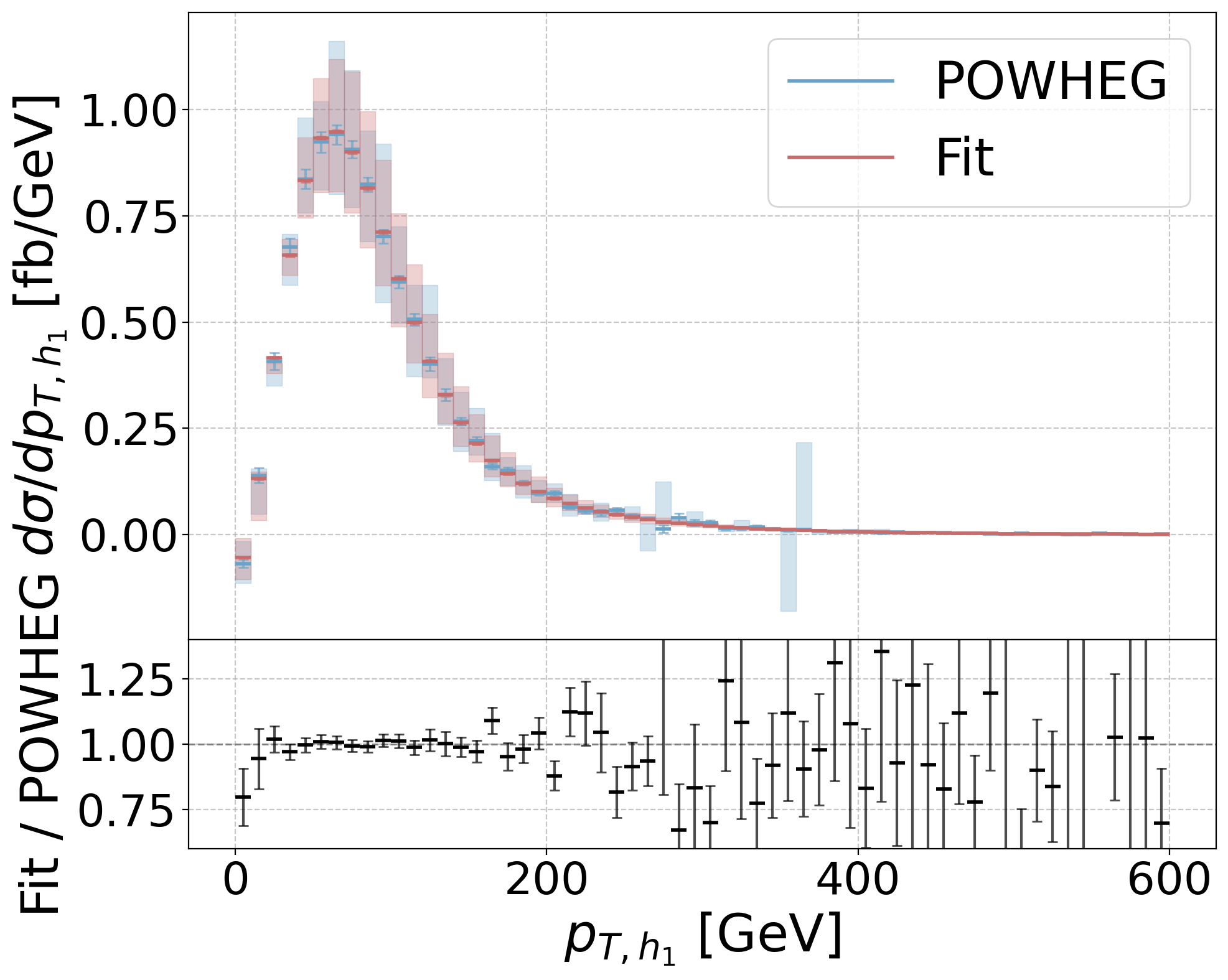}
    \includegraphics[width=0.3\textwidth]{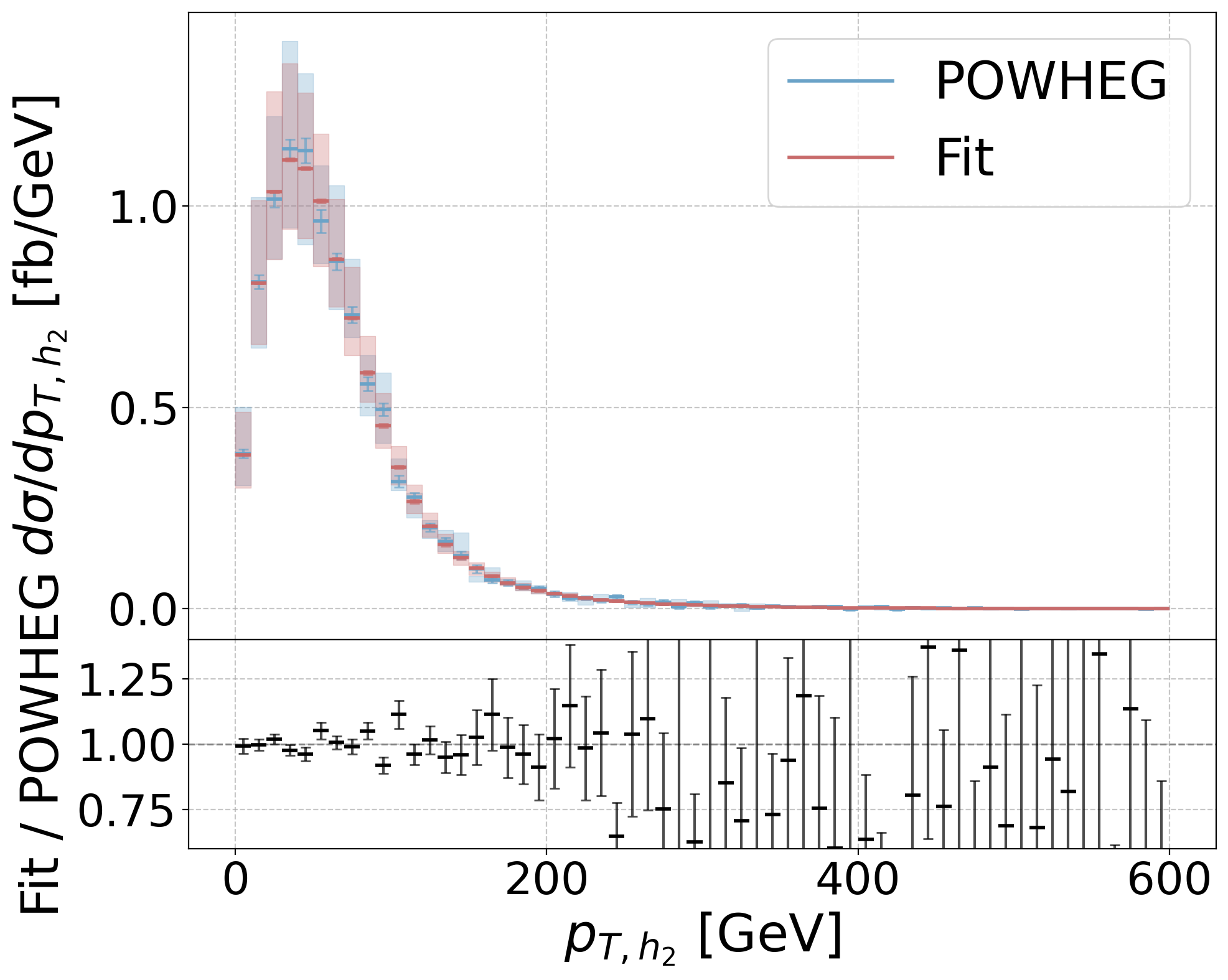}
    \caption{Differential distributions for HEFT benchmark BM1 (blue: POWHEG, red: fit). Scale and statistical uncertainties are included. The fit reproduces the POWHEG prediction within uncertainties.}
    \label{fig:HEFT_BM1}
\end{figure}

Figure~\ref{fig:HEFT_BM1} shows distributions for BM1. 
Compared to the SM, the spectra are strongly enhanced near threshold and shift
toward lower values: the $m_{hh}$ peak moves from about 380\,GeV to 280\,GeV,
and the $p_{T,h_1}$ peak from about 145\,GeV to 65\,GeV, while the peak height
increases by factors of about 7 and 5, respectively.  
The fit reproduces the POWHEG shapes and scale dependence within statistical uncertainties across the full kinematic range. Similar agreement is found for BM3 and BM6 (not shown), where the fit accurately captures the high-mass tail (BM3) and the double-peak structure arising from reversed triangle-box interference (BM6). In all cases, statistical uncertainties are largest near the \(2m_h\) threshold due to sparse sampling in the two-loop virtual grid.

\begin{figure}[htb]
    \centering
    \includegraphics[width=0.4\textwidth]{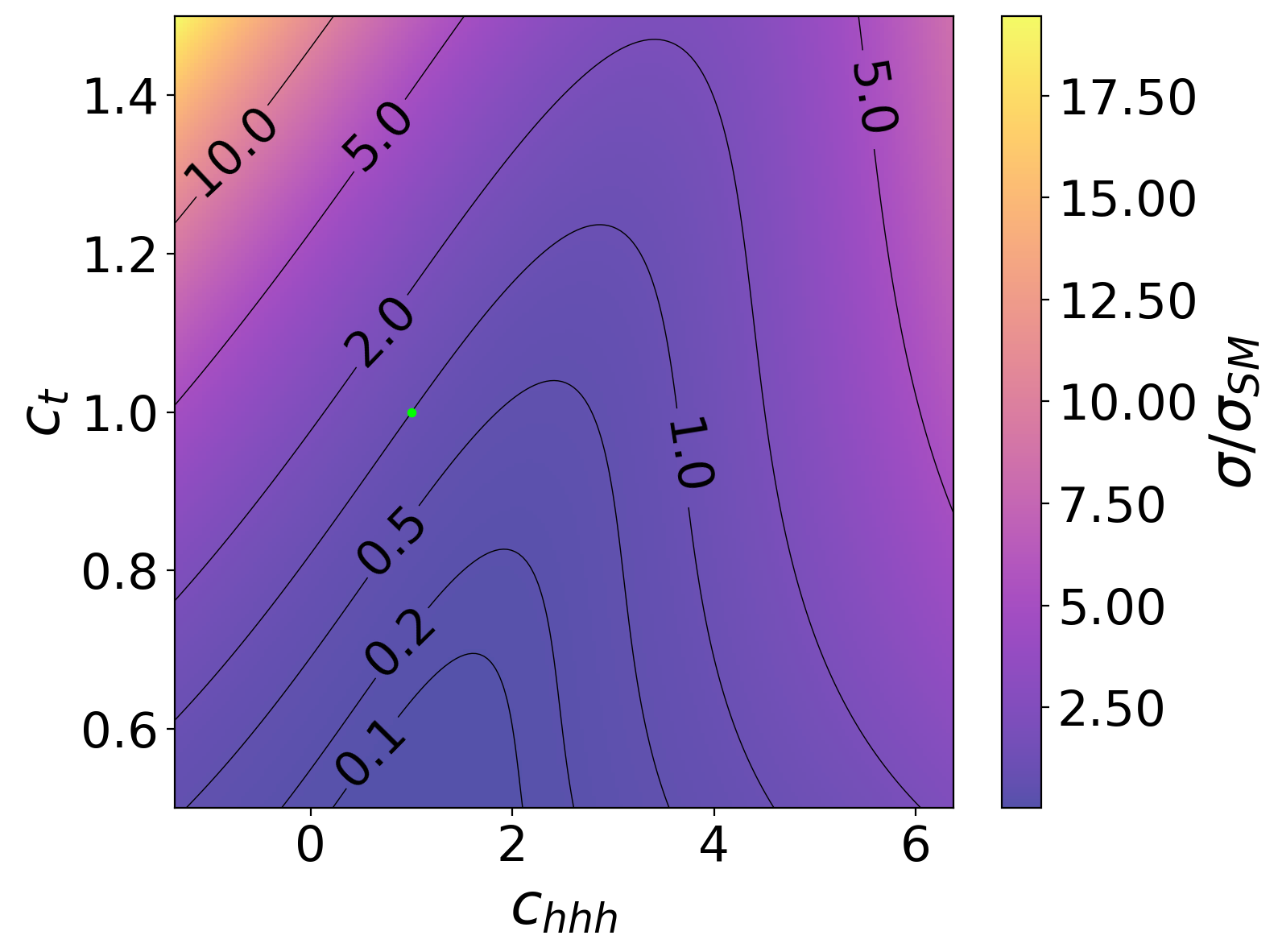}
    \includegraphics[width=0.4\textwidth]{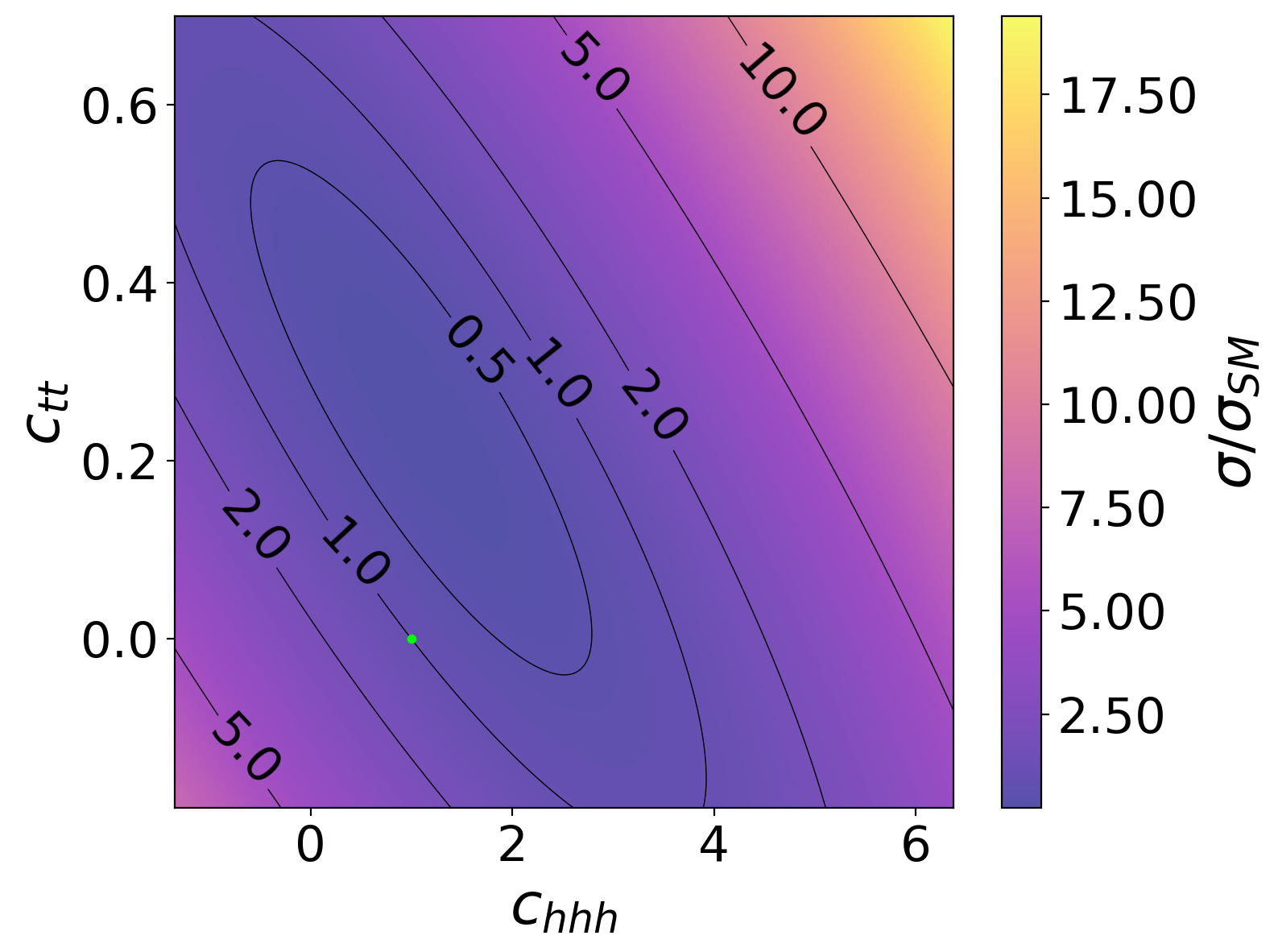}
    \includegraphics[width=0.4\textwidth]{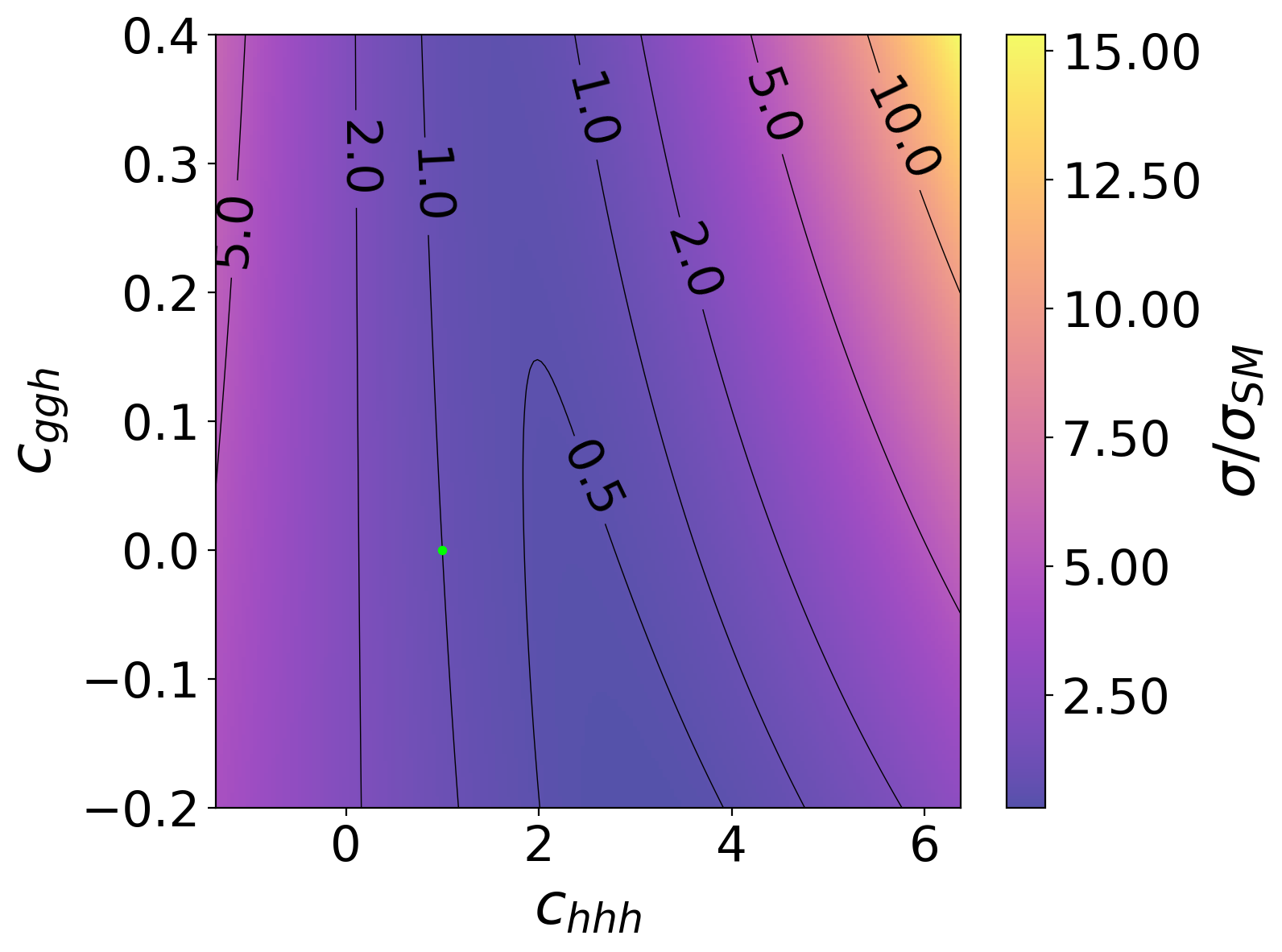}
    \includegraphics[width=0.4\textwidth]{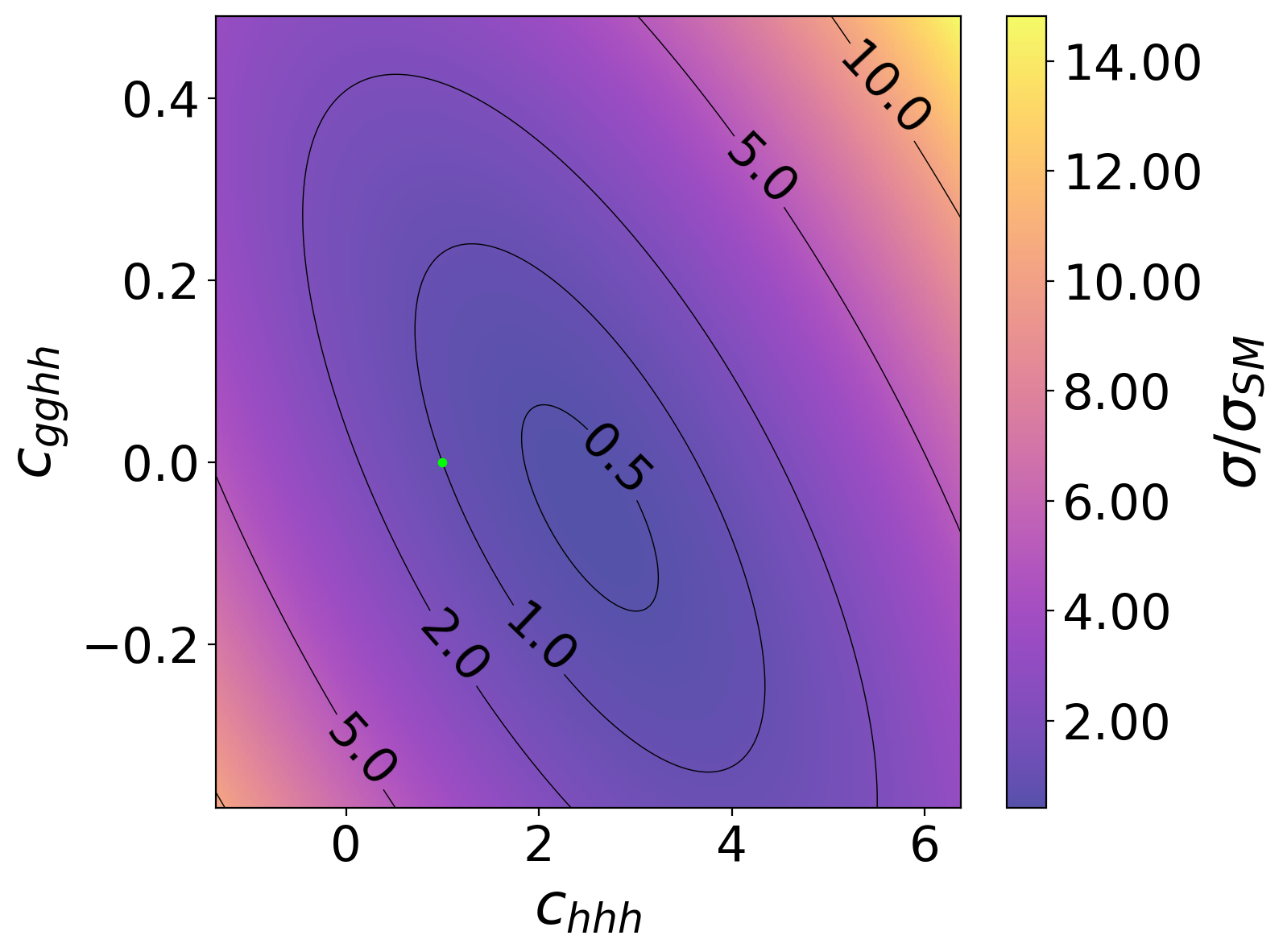}
    \caption{Contours of \(\sigma/\sigma_{\text{SM}}\) in HEFT at NLO QCD. Black lines: contours; bright-green dot: SM point.}
    \label{fig:ContourPlt_chhh}
\end{figure}

Figure~\ref{fig:ContourPlt_chhh} shows contours of the inclusive cross section ratio \(\sigma/\sigma_{\text{SM}}\) in selected Wilson-coefficient planes, where the scanned ranges of the Wilson coefficients are set by the experimental bounds from Refs.~\cite{CMS:2025ngq,ATLAS:2024ish}. The SM point (bright-green dot) lies near the minimum in the \(c_{hhh}\)-\(c_t\) plane, as expected from destructive triangle-box interference. Deviations in \(|c_{hhh}|\) increase the rate rapidly, reaching factors of 10--18 at the boundaries. The minimum shifts to lower \(c_{hhh}\) for small \(c_t\) or large \(c_{tt}\). The \(c_{ggh}\) dependence is weak (nearly vertical contours), while \(c_{tt}\) and \(c_{gghh}\) can produce significant enhancements, especially at large \(c_{hhh}\).

\begin{figure}[htb]
    \centering
    \includegraphics[width=0.33\textwidth]{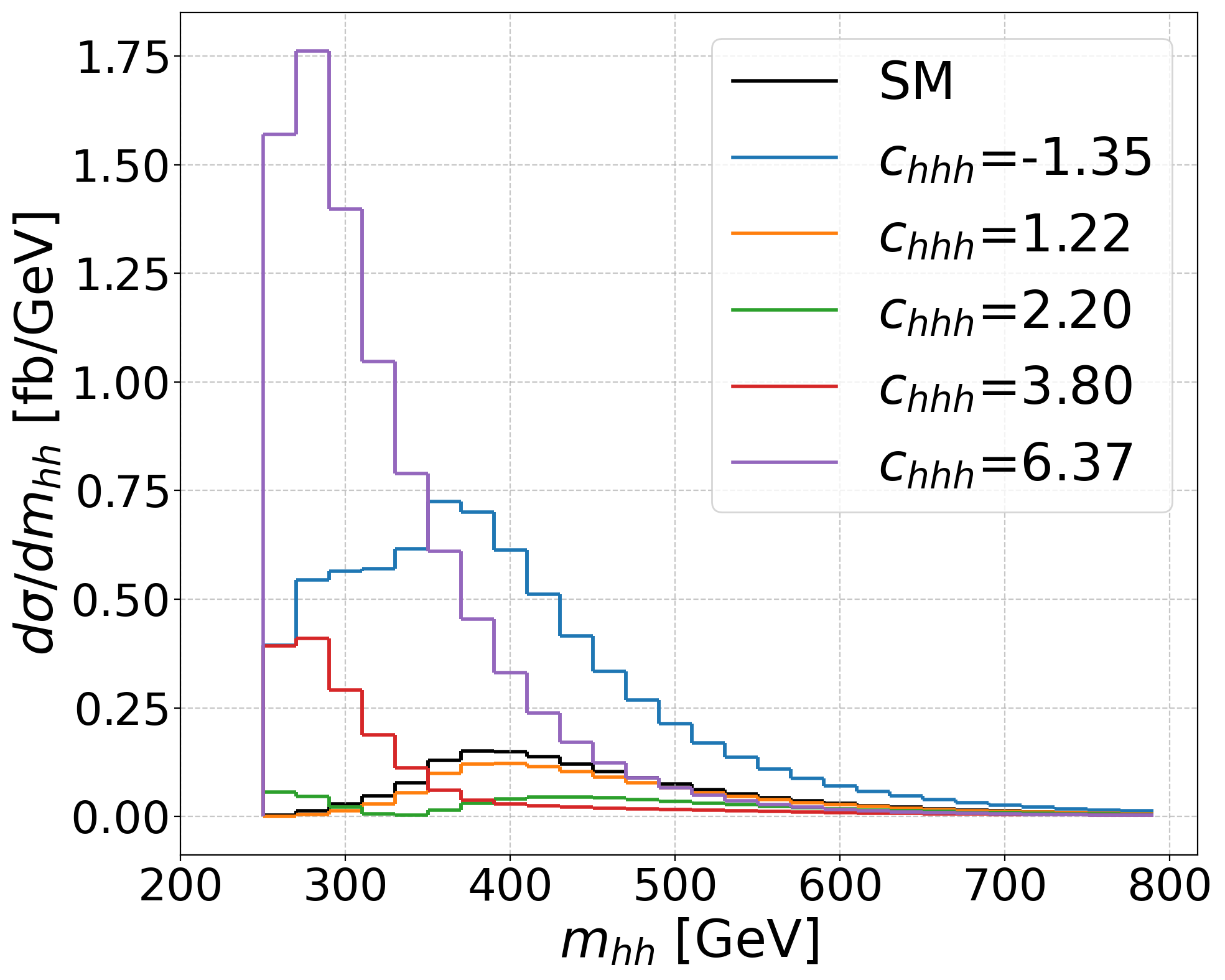}
    \includegraphics[width=0.33\textwidth]{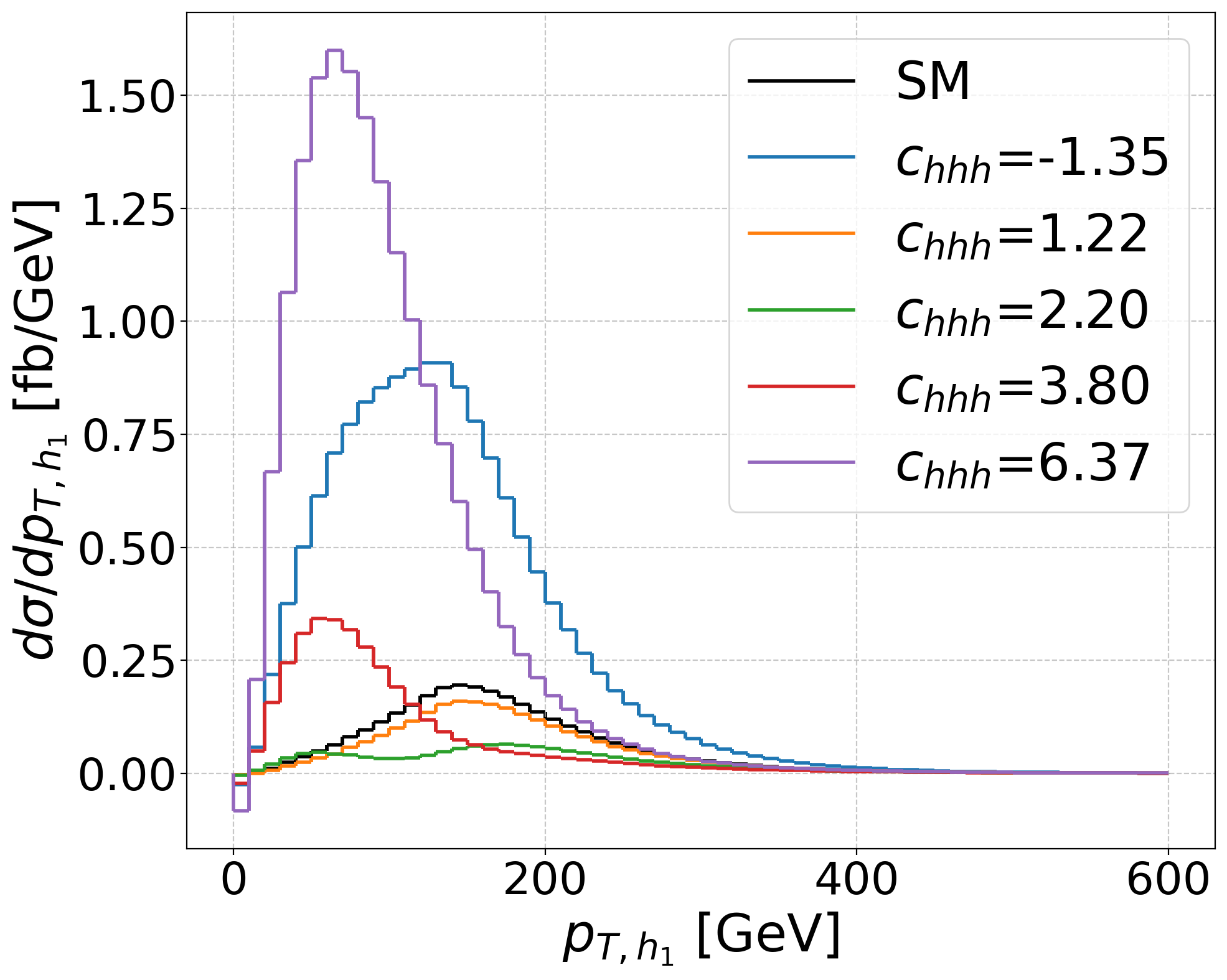}
    \caption{Differential distributions in HEFT for varying \(c_{hhh}\) (\(-1.35\) to \(6.37\)) with all other coefficients at SM values. Left: \(m_{hh}\); right: \(p_{T,h_1}\).}
    \label{fig:VarPlot_HEFT_chhh}
\end{figure}

\begin{figure}[htb]
    \centering
    \includegraphics[width=0.33\textwidth]{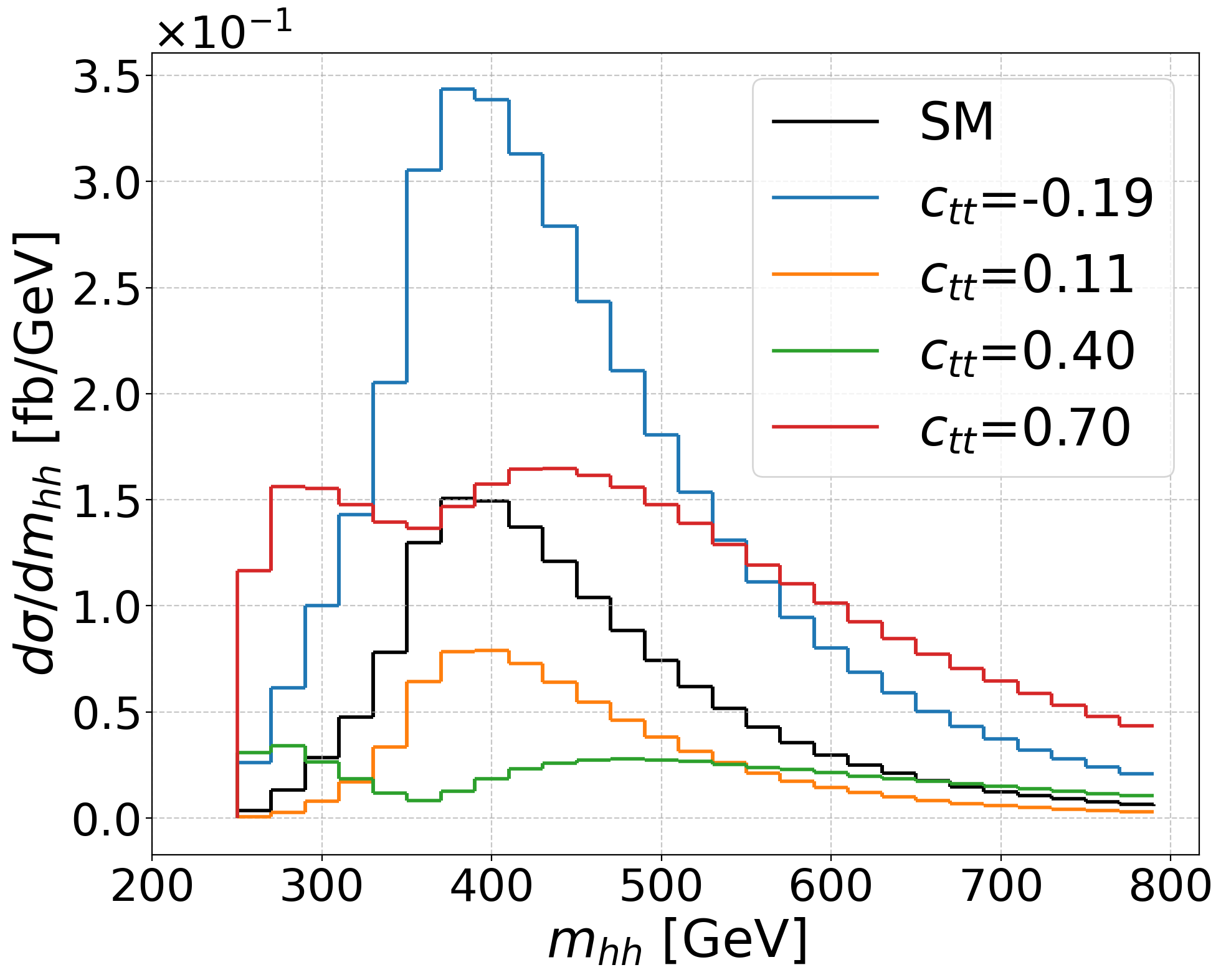}
    \includegraphics[width=0.33\textwidth]{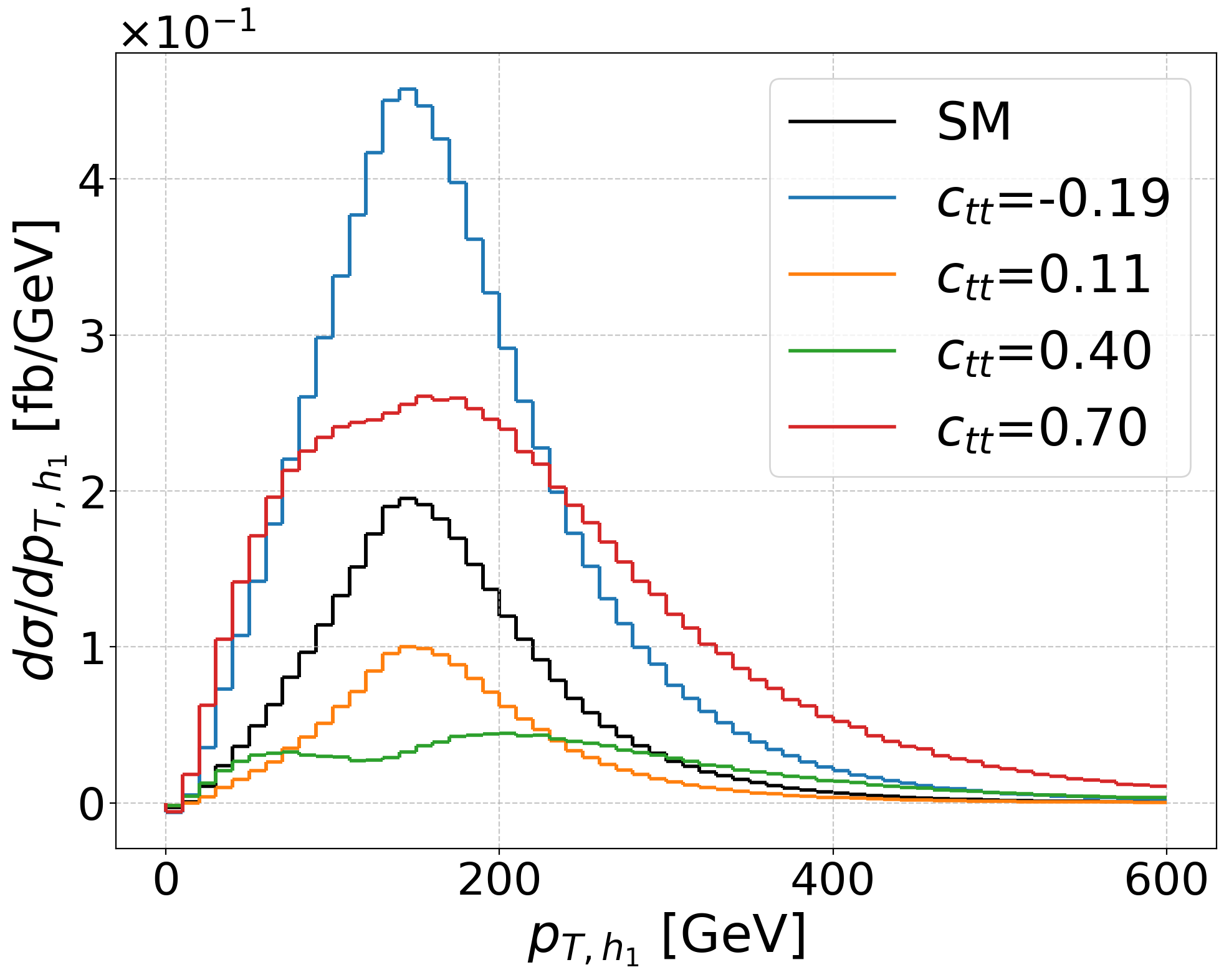}
    \caption{Differential distributions in HEFT for varying \(c_{tt}\) (\(-0.19\) to \(0.70\)). Left: \(m_{hh}\); right: \(p_{T,h_1}\).}
    \label{fig:VarPlot_HEFT_ctt}
\end{figure}

Differential dependence on individual couplings (all others fixed to SM values) is shown in Figs.~\ref{fig:VarPlot_HEFT_chhh} and \ref{fig:VarPlot_HEFT_ctt}. Large \(|c_{hhh}|\) increases the rate and shifts the \(m_{hh}\) peak towards lower values. Positive \(c_{tt}\) produces a double-peak structure in both \(m_{hh}\) and \(p_{T,h_1}\). The effect of \(c_{gghh}\) (not shown) is milder and mainly modifies the relative height of the two peaks.

\subsection{SMEFT}
\label{sec:results_smeft}

In SMEFT we consider both linear and quadratic truncations of the amplitude squared, see Eqs.~\ref{eq:linear} and \ref{eq:quadratic}. To ensure physical (positive) differential cross sections, the linear bounds were adjusted relative to those in Refs.~\cite{terHoeve:2025gey,DiNoi:2025uhu}. The resulting ranges are given in Table~\ref{tab:SMEFT_bounds_adjusted}. The dominant operators are \(C_{H,\mathrm{kin}}\), \(C_H\), and \(C_{uH}\); the four-fermion operators \(C_{Qt}^{(1,8)}\) are negligible.

\begin{table}[htb]
\footnotesize
\centering
\caption{Bounds on dimension-6 SMEFT coefficients (no RGE running). Linear bounds have been tightened to guarantee positive differential cross sections in all bins. Combined bounds indicate the region considered in both truncations.}
\begin{tabular}{l|cccc}
\hline
Wilson coefficient & Linear & Quadratic & Positive-only Linear & Combined \\
\hline
\(C_{H,\mathrm{kin}}\) & \([-2.10, 2.08]\) & \([-1.82, 1.28]\) & \([-2.10, 0.57]\) & \([-2.10, 0.57]\) \\
\(C_H\)             & \([-6.87, 5.17]\)  & \([-8.87, 2.67]\)  & \([-0.27, 5.17]\)  & \([-0.27, 2.67]\) \\
\(C_{uH}\)          & \([-4.41, 2.84]\)  & \([-3.22, 3.16]\)  & \([-1.13, 2.84]\)  & \([-1.13, 2.84]\) \\
\(C_{HG}\)          & \([-0.025, 0.012]\)& \([-0.019, 0.006]\)& \([-0.0033, 0.0038]\)& \([-0.0033, 0.006]\) \\
\(C_{tG}\)          & \([-0.098, 0.23]\) & \([0.028, 0.19]\)  & \([-0.098, 0.19]\) & \([0.028, 0.19]\) \\
\(C_{Qt}^{(1)}\)    & \([-10.99, 6.71]\) & \([-1.37, 2.69]\)  & \([-10.99, 6.71]\) & \([-1.37, 2.69]\) \\
\(C_{Qt}^{(8)}\)    & \([-9.50, 58.36]\) & \([-4.09, 6.20]\)  & \([-9.5, 21.28]\)  & \([4.09, 6.20]\) \\
\hline
\end{tabular}
\label{tab:SMEFT_bounds_adjusted}
\end{table}

\begin{figure}[htb]
    \centering
    \includegraphics[width=0.33\textwidth]{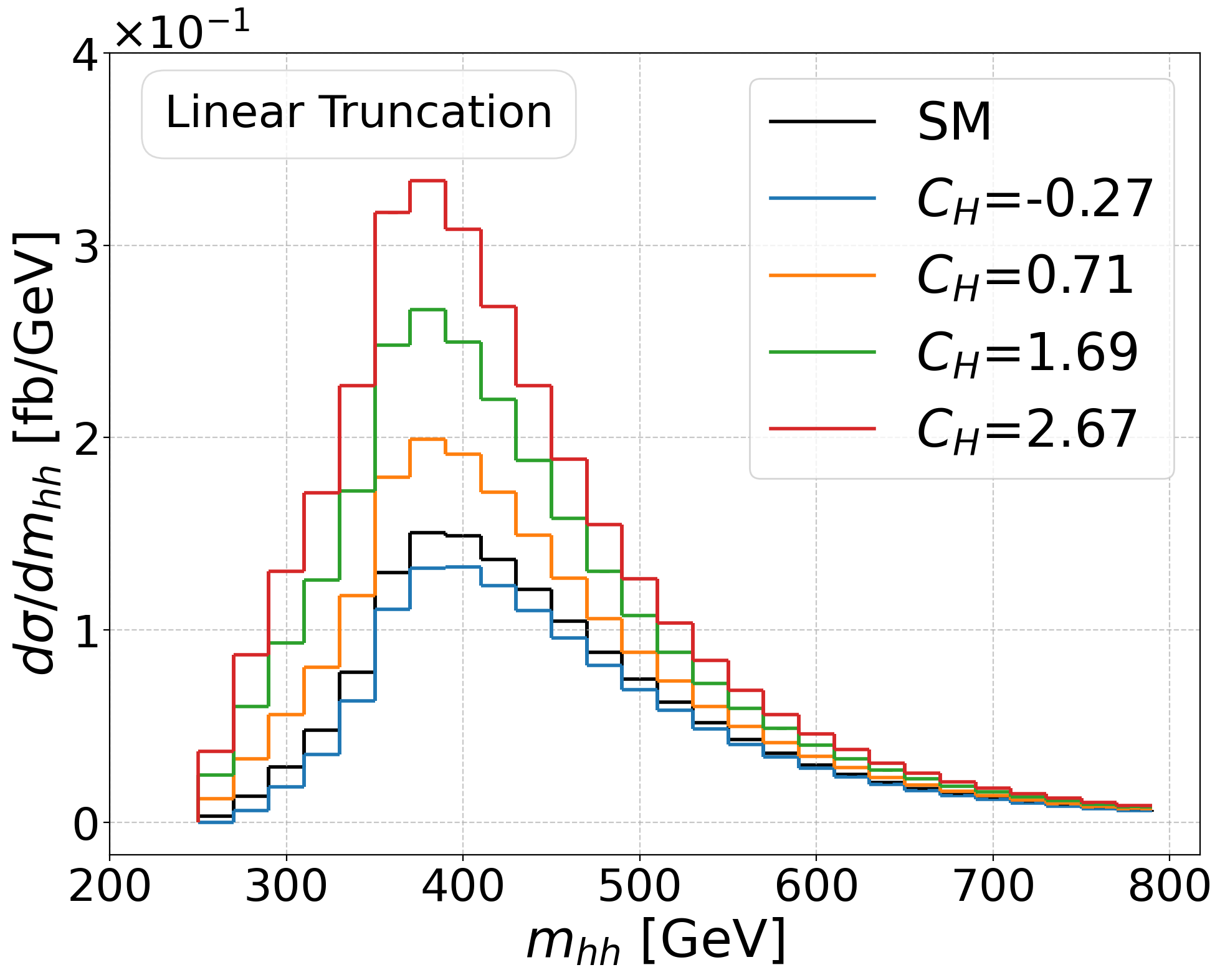}
    \includegraphics[width=0.33\textwidth]{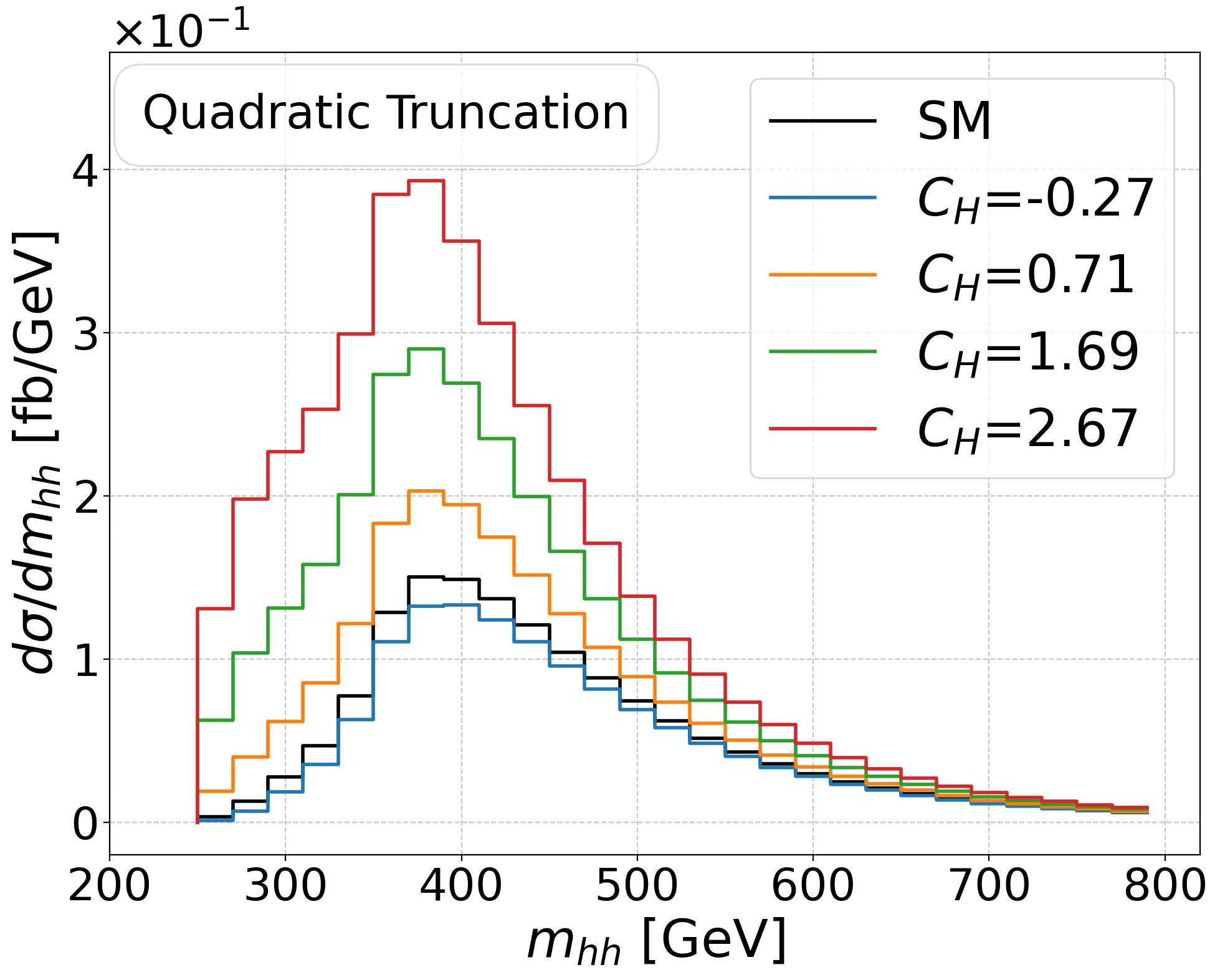}\\[1em]
    \includegraphics[width=0.33\textwidth]{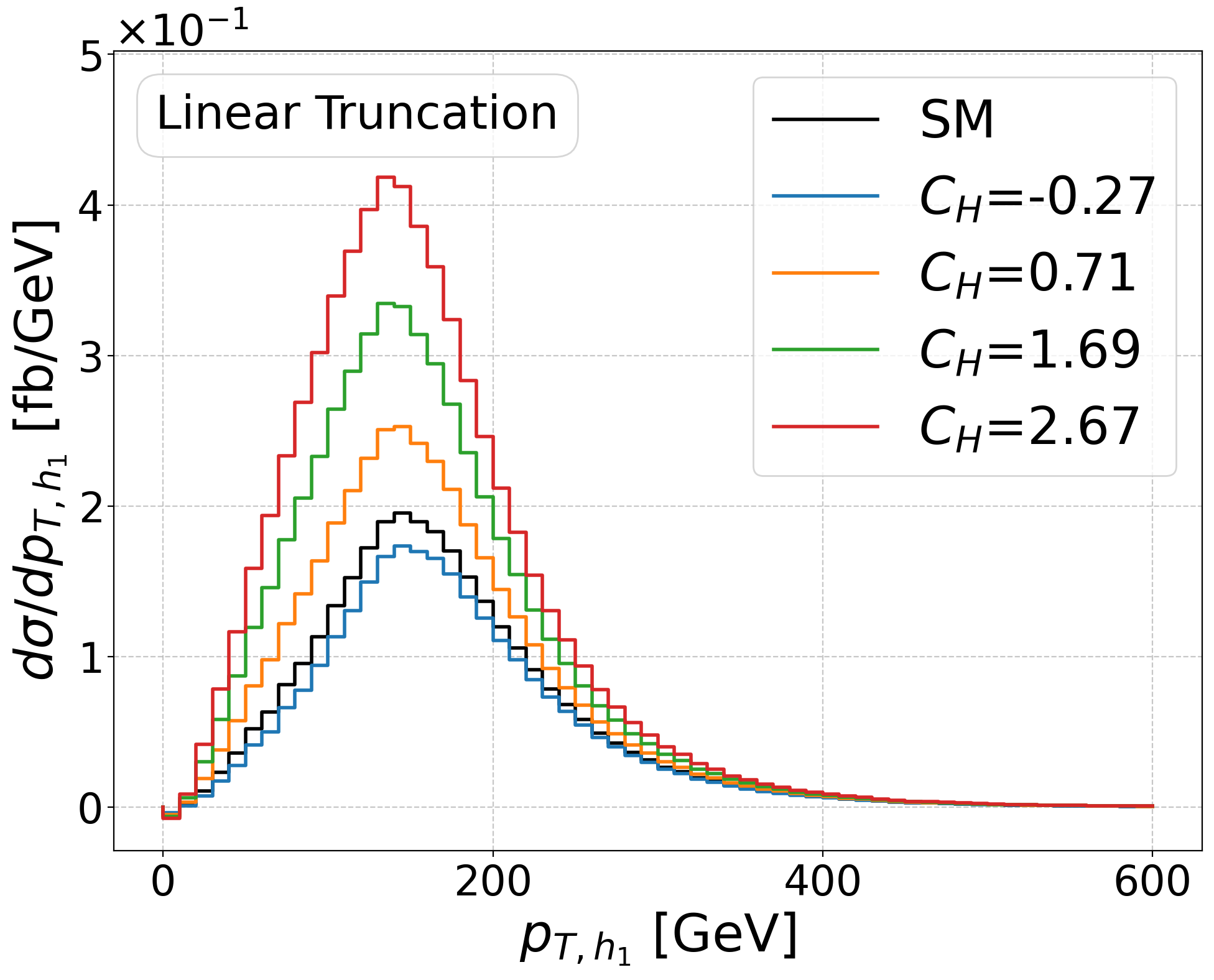}
    \includegraphics[width=0.33\textwidth]{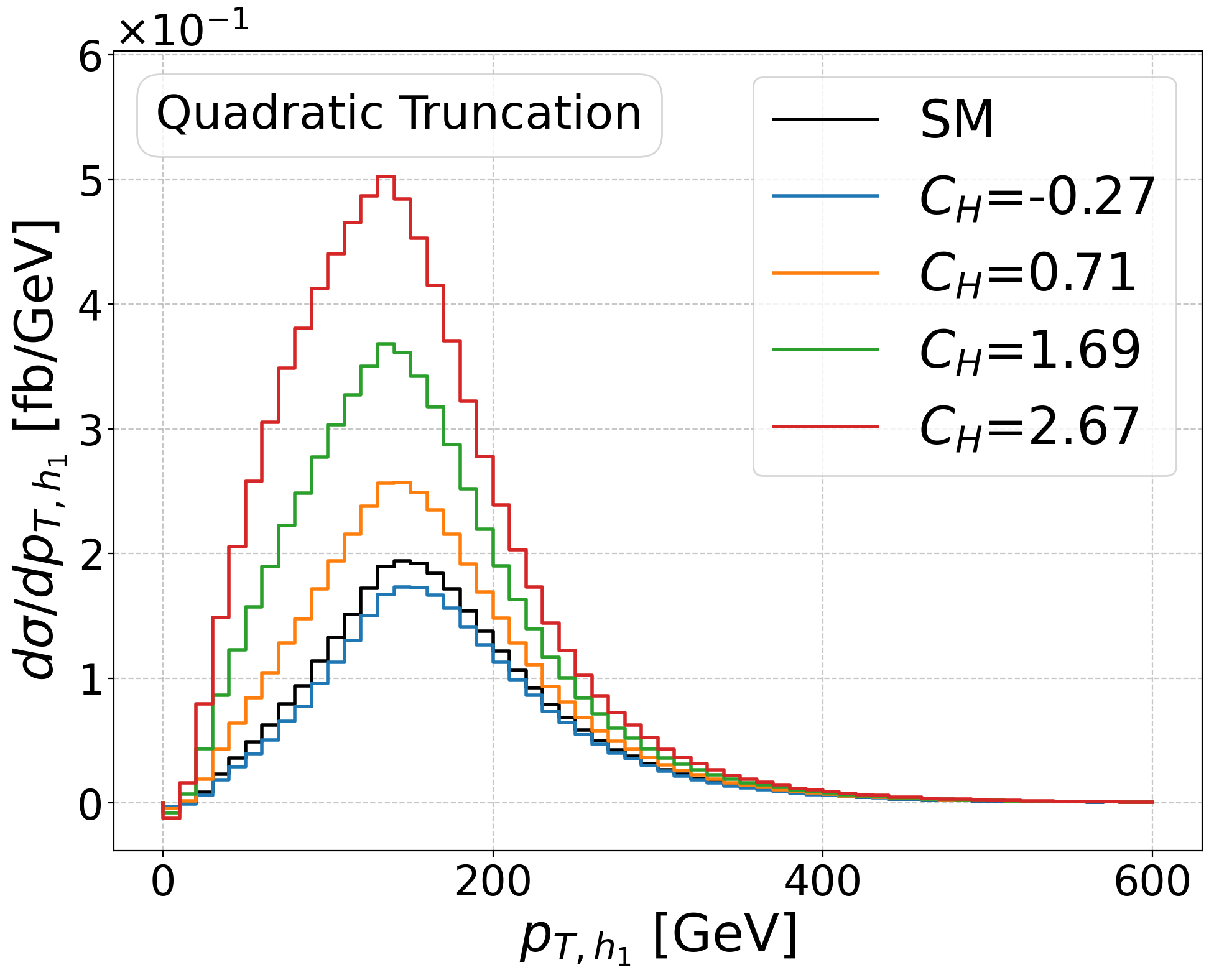}
    \caption{Effect of \(C_H\) in SMEFT. Left column: linear truncation; right column: quadratic truncation. Top row: \(m_{hh}\); bottom row: \(p_{T,h_1}\). Quadratic terms increase the rate and distort the low-mass shape.}
    \label{fig:VarPlot_CH}
\end{figure}

The quadratic truncation systematically increases the inclusive rate relative to the linear one. For \(C_H\), it also induces a shape change: the \(m_{hh}\) spectrum develops a steeper low-mass rise near the \(2m_h\) threshold due to \(\mathcal{O}(1/\Lambda^4)\) momentum-dependent terms. This is visible in Fig.~\ref{fig:VarPlot_CH}.

\begin{figure}[htb]
    \centering
    \includegraphics[width=0.4\textwidth]{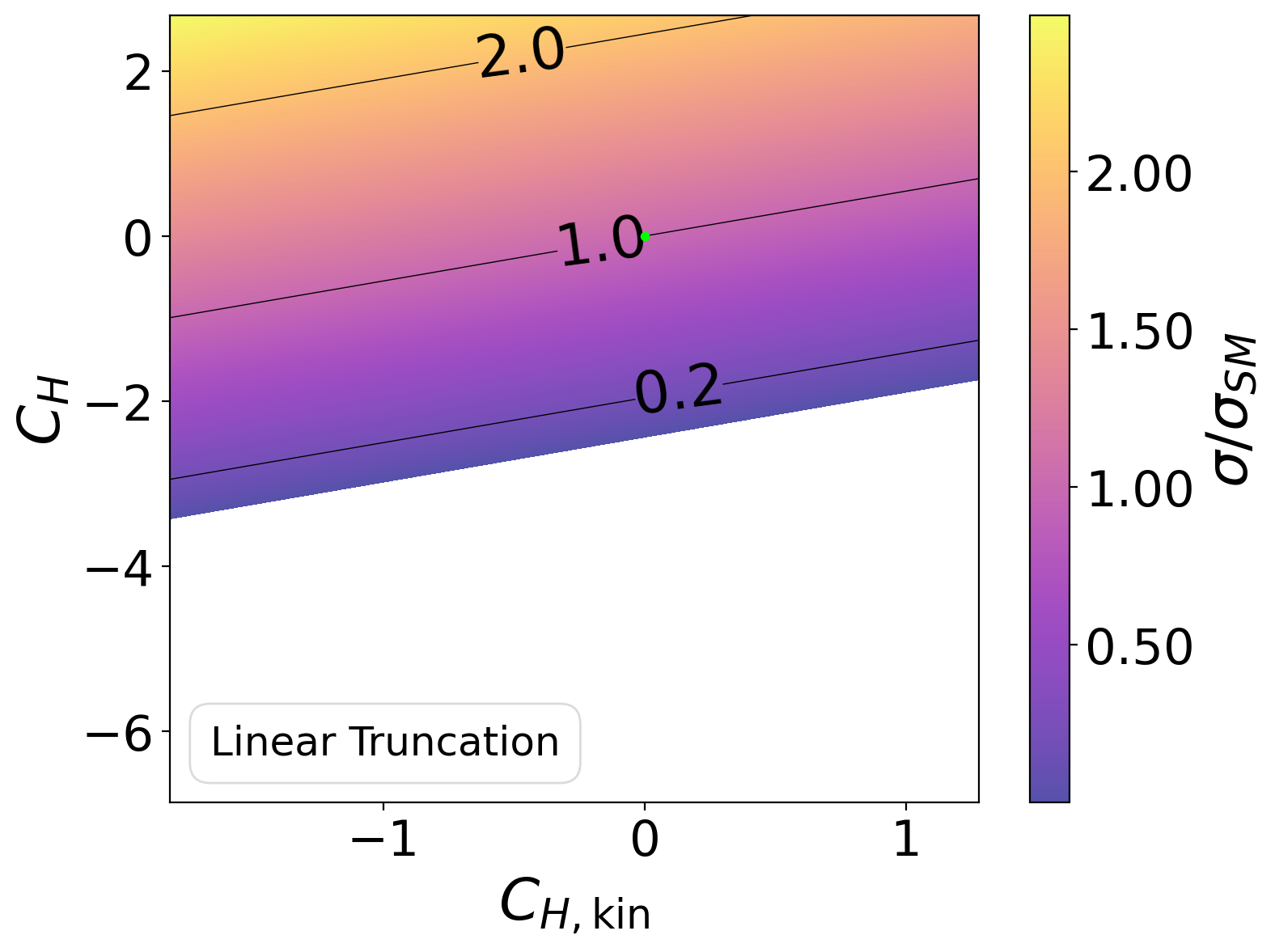}
    \includegraphics[width=0.4\textwidth]{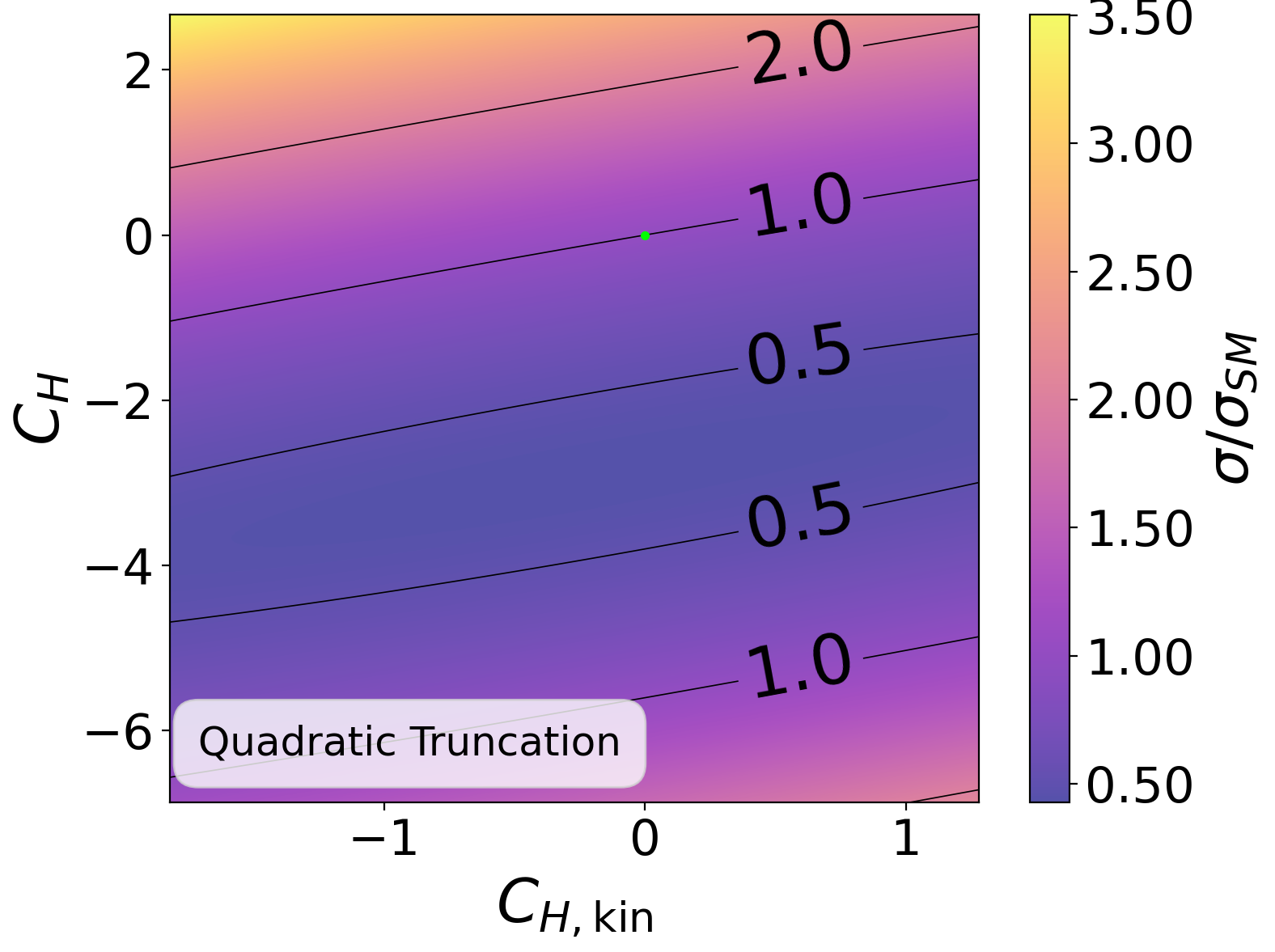}
    \caption{Contours of \(\sigma/\sigma_{\text{SM}}\) in the \((C_{H,\mathrm{kin}},C_H)\) plane. Left: linear; right: quadratic truncation. Black lines: contours; bright-green dot: SM.}
    \label{fig:ContourPlot_CHkin}
\end{figure}

\begin{figure}[htb]
    \centering
    \includegraphics[width=0.4\textwidth]{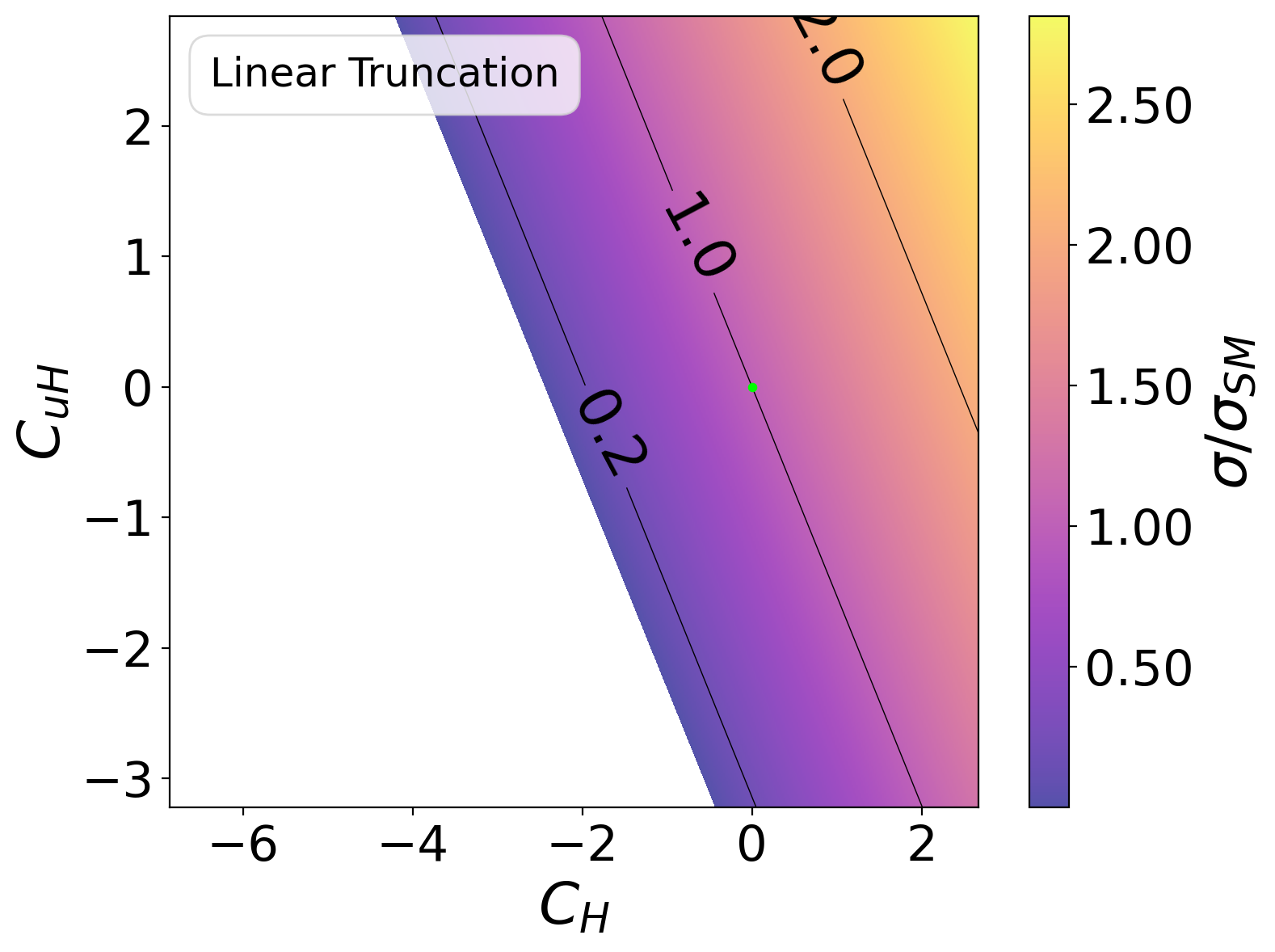}
    \includegraphics[width=0.4\textwidth]{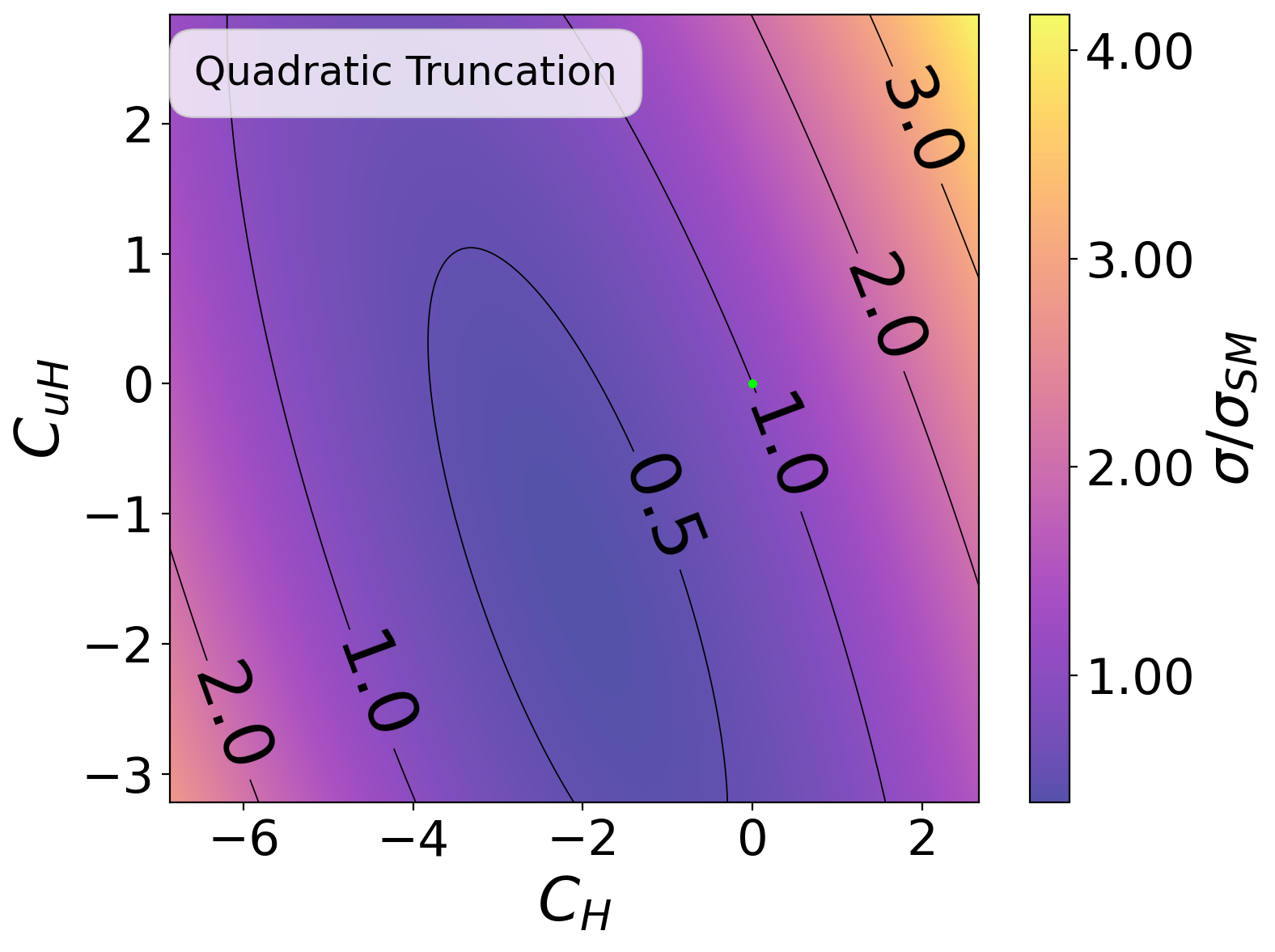}
    \caption{Contours of \(\sigma/\sigma_{\text{SM}}\) in the \((C_H,C_{uH})\) plane. The quadratic truncation resolves the linear destructive-interference region into a closed minimum and produces a steep rise at large Wilson coefficients.}
    \label{fig:ContourPlot_CuH}
\end{figure}

    Contours of \(\sigma/\sigma_{\text{SM}}\) are shown in Figs.~\ref{fig:ContourPlot_CHkin}--\ref{fig:ContourPlot_CuH}. 
    White regions correspond to unphysical negative cross sections. The dominant operators \(C_{H,\mathrm{kin}}\), \(C_H\), and \(C_{uH}\) drive the rate. In the quadratic truncation the contours develop significant curvature and the overall rate is enhanced, reaching values well above \(2\sigma_{\text{SM}}\) at the corners of the scanned region. \(C_{HG}\) and \(C_{tG}\) provide subleading contributions, while the four-fermion operators have negligible impact.

\clearpage

In summary, the surrogate models reproduce the full NLO POWHEG results with high fidelity across both frameworks. Quadratic SMEFT effects are phenomenologically relevant for both rates and shapes, particularly for the dominant operators \(C_H\) and \(C_{uH}\).

\section{Conclusions}

We have presented polynomial parametrisations of the NLO QCD cross sections for Higgs boson pair production in HEFT and SMEFT, based on a novel method.
The Latin Hypercube Sampling, combined with multi-label stratification and cross-validation, ensures robust coverage of the EFT parameter space. The reduced-$\chi^2$ distributions (\autoref{fig:chi_squared_HEFT}, \ref{fig:SMEFTl_chi2} and \ref{fig:SMEFTq_chi2}) confirm that the surrogate model reproduces the genuine \texttt{POWHEG} predictions across all benchmark points and kinematic observables with good agreement. Notably, the fit uncertainties are systematically smaller than the statistical uncertainties of the \texttt{POWHEG} samples. 

In SMEFT the primary drivers of the cross sections are $C_H$, $C_{H,\text{kin}}$ and $C_{uH}$. The small impact of  $C_{tG}$, $C_{Qt}^{(1)}$ and $C_{Qt}^{(8)}$ aligns with loop-counting expectations in SMEFT, where these operators are suppressed relative to the leading contributions.
Future work could extend this approach to NLO EW or include additional observables to further constrain the EFT parameter space. Our ultimate goal is to extend this method to event-level weights with sufficient accuracy.

A further step in accuracy would be an upgrade to (approximate) NNLO QCD. At the level of the total cross section, such a parametrisation already exists in HEFT~\cite{deFlorian:2021azd}, and at the differential level the polynomial structure at NNLO QCD -- with 25 different coupling combinations -- is known, so that our fitting procedure extends in a straightforward way. The main bottleneck is the availability of sufficiently dense NNLO differential predictions; in particular, the two-loop virtual grid currently in use has been constructed based on SM-type event distributions and is not very dense in the low- and high-energy regions of the $\mhh$ spectrum, but work to improve this situation is in progress.

\section*{Acknowledgements}

We thank Alexandra Carvalho, Matheus Coelho and Torben Lange for comparison of the coefficients and for very useful conversations.
The research of BC and GH were supported by the Deutsche Forschungsgemeinschaft (DFG, German Research Foundation) under grant 396021762 - TRR 257.
The authors acknowledge support by the state of Baden-W\"urttemberg through bwHPC.

\bibliographystyle{SciPost_bibstyle}
\bibliography{HHEFT}
\clearpage

\appendix
\section{Reduced-$\chi^2$ SMEFT}
\label{Appendix:reduced_chi_2}

\begin{figure}[H]
    \centering
    \includegraphics[width=0.9\linewidth]{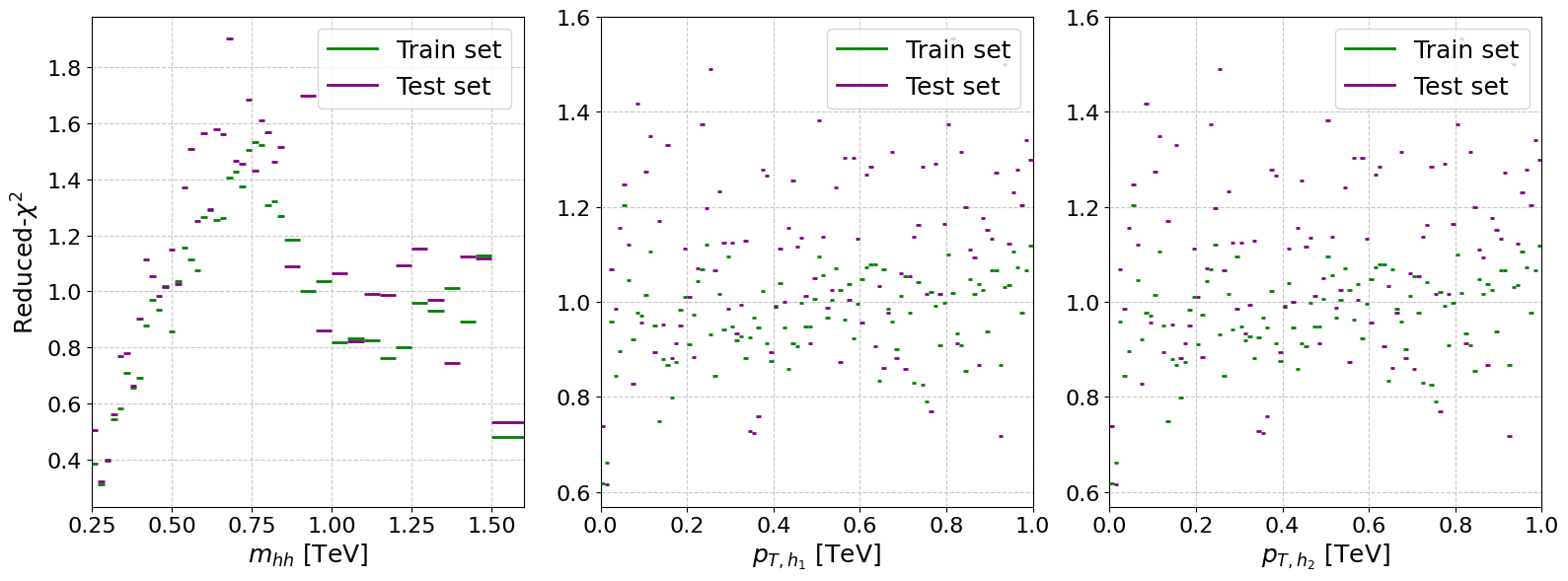}
    \caption{Train and test scores for the linear truncation in SMEFT per differential $m_{hh}, p_{T,h_1}\,,p_{T,h_2}$. Each value is displayed as a horizontal bar spanning the full width of its bin. Bin sizes are set to: $20$~GeV bins in the range $250 \leq \mhh < 850$~GeV, $50$~GeV bins for $850 \leq \mhh < 1500$~GeV, and a single final overflow bin for the remainder of the spectrum, in $\mhh$; and $10$~GeV bins everywhere in $p_{T,h_i}$.}
    \label{fig:SMEFTl_chi2}
\end{figure}

\begin{figure}[H]
    \centering
    \includegraphics[width=0.9\linewidth]{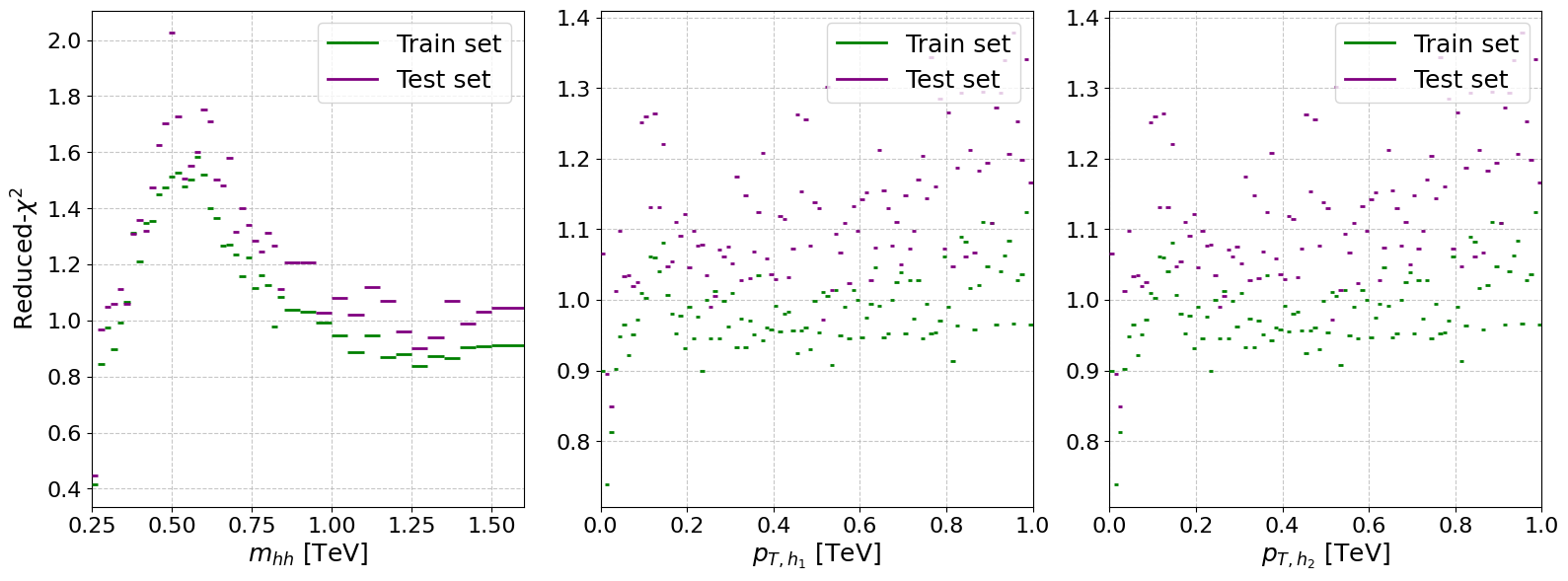}
    \caption{Train and test scores for the quadratic truncation in SMEFT per differential $m_{hh}, p_{T,h_1}\,,p_{T,h_2}$. Each value is displayed as a horizontal bar spanning the full width of its bin. Bin sizes are set to: $20$~GeV bins in the range $250 \leq \mhh < 850$~GeV,$50$~GeV bins for $850 \leq \mhh < 1500$~GeV, and a single final overflow bin for the remainder of the spectrum, in $\mhh$; and $10$~GeV bins everywhere in $p_{T,h_i}$.} 
    \label{fig:SMEFTq_chi2}
\end{figure}

\vfill
\newpage

\end{document}